\documentclass{aa}

\usepackage{graphicx}
\usepackage{txfonts}
\usepackage[T1]{fontenc}
\usepackage{amsmath}
\usepackage{booktabs}
\usepackage{xcolor}
\usepackage{hyperref}
\usepackage{natbib}
\usepackage{orcidlink}

\newcommand{\licar}{\textsc{LiCAR}}
\newcommand{\taurex}{\texttt{TauREx}}

\hypersetup{colorlinks=true,linkcolor=blue,citecolor=blue,filecolor=blue,urlcolor=blue}
\makeatletter
\newcommand{\citepbreak}[1]{{\def\NAT@nmfmt##1{{\NAT@up##1}}\citep{#1}}}
\makeatother

\begin{document}

\title{LightCurve-aware Atmospheric Retrieval (\licar{})}
\subtitle{I. Test on JWST NIRSpec observations of WASP-39\,b}
\titlerunning{\licar{} I: NIRSpec observations of WASP-39\,b}
\authorrunning{D. Srivastava et al.}

\author{D.~Srivastava\,\orcidlink{0009-0009-1630-4643}\corrauth{divyansh@doktorant.umk.pl}\inst{1}
\and A.~Niedzielski\,\orcidlink{0000-0002-0587-8854}\inst{1}
\and Q.~Changeat\,\orcidlink{0000-0001-6516-4493}\inst{2}}

\institute{Institute of Astronomy, Faculty of Physics, Astronomy and Informatics, Nicolaus Copernicus University, Grudzi\k{a}dzka 5, 87-100 Toru\'n, Poland
  \and
  Kapteyn Astronomical Institute, University of Groningen, Landleven 12, 9747 AD Groningen, The Netherlands}

\date{Received dd Month yyyy / Accepted dd Month yyyy}

\abstract
{Usually, exoplanet atmospheric retrievals fit a transmission spectrum, which is reduced from the lightcurves channel by channel, with independent depth uncertainties. Such a reduction hides the effect of systematics shared between channels in James Webb Space Telescope data.}
{We present LightCurve-aware Atmospheric Retrieval (\licar{}), which fits an atmospheric model directly to the spectroscopic lightcurves.}
{\licar{} samples the atmosphere together with the transit times, depth offsets, and instrumental trends, along with a suitable model of the shared noise. We tested the retrieved uncertainties on simulated Near Infrared Spectrograph (NIRSpec) G395H lightcurves with known shared noise, and applied \licar{} and a traditional two-step analysis to NIRSpec G395H, PRISM, and G140H transits of WASP-39\,b.}
{When the noise covariance is known, traditional fitting of the spectrum or of the lightcurves with \licar{} constrains the atmosphere equally well. When shared noise is treated as independent, both approaches underestimate their uncertainties, but the two-step analysis more severely, and this cannot be discerned from the fit to the spectrum. A common-mode template or a Gaussian process with the same amplitude in every channel does not correct for this shared noise, but one whose amplitude is learned for each channel brings the uncertainties close to the correct values. From the G395H data alone, \licar{} finds the same atmosphere for every noise treatment, whereas the two-step analysis also allows a second solution, looking almost the same in the spectrum, with about a hundred times less water. Adding the G140H and PRISM data removes the second solution, and both analyses agree.}
{\licar{} helps to show that fitting the lightcurves directly matters most when the noise is shared between channels and the spectrum alone allows more than one solution of the atmosphere.}


\maketitle
\nolinenumbers

\section{Introduction}\label{sec:intro}

During a transit, the atmosphere of a planet absorbs the starlight differently at different wavelengths which also makes the transit depth change with wavelength \citep{Seager2000,Brown2001}. Such a transmission spectrum provided the first detection of an atmosphere on an exoplanet through sodium absorption in HD\,209458\,b \citep{Charbonneau2002}. Since then, the technique of sampling an atmospheric model to fit the spectrum has become the standard way to measure abundances, clouds, temperature-pressure profile, etc.  \citep{Madhusudhan2009,Madhusudhan2019}. We are in the era of the James Webb Space Telescope (JWST) now. With JWST, a single transit of WASP-39\,b was enough to detect CO$_2$, H$_2$O, and SO$_2$ \citepbreak{Alderson2023,Rustamkulov2023,JWSTERS2023}.

The process of atmospheric retrieval from the transmission spectra is usually divided into two steps. In the first step, the lightcurve of each channel is fitted separately with a transit model and a model of the instrumental trends giving one transit depth and one uncertainty per channel. Then, an atmospheric model is fitted to the resulting spectrum. We call this the traditional two-step analysis. The spectrum is thus a summary statistic of the lightcurves \citep{Changeat2024}. A summary does not necessarily lose information like for Gaussian noise with a known covariance, data can be compressed with little or no loss of information about the parameters \citep{Tegmark1997,Heavens2000}. The weak point is the covariance. If the noise of each channel is independent of the others, then so are the depths. If part of the noise is shared, for example when a whole group of channels moves up together for a few exposures, the errors related to their depths are also correlated. Then the spectrum contains fewer independent measurements than the retrieval in the second step assumes.

Time-correlated noise has been a known issue of transit observations for the last two decades \citep{Pont2006,Carter2009}. With the Near Infrared Camera and Multi-Object Spectrometer of the Hubble Space Telescope, the detections of molecules depended on how the instrumental systematics were modelled \citep{Swain2008,Gibson2011}. This led to the treatment of the systematics as noise and marginalising over them with Gaussian processes (GPs; \citealt{Gibson2012}). Many systematics are indeed common to every channel and the general technique to remove them is through the common-mode or divide-white correction with the help of a time series taken from the white-light lightcurve \citep{Deming2013,Stevenson2014}. But this technique has its problem as it can introduce an offset in the spectrum \citep{Fortune2024} and more importantly, in its basic form, it assumes that the shared variation has the same fractional amplitude in every channel. This is not always the case in the JWST data. In spectra from the Near Infrared Imager and Slitless Spectrograph (NIRISS), the errors of different channels are correlated \citep{Holmberg2023}. In the Near Infrared Spectrograph (NIRSpec) G395H transit of WASP-39\,b, the tilt of a mirror segment produced a step in the flux for which the size depended on wavelength \citep{Alderson2023}. In other G395H observations, the systematics that follow the position and shape of the spectral trace are strongest between 2.8 and 3.5\,$\mu$m \citep{Gordon2026}. But how much of the shared noise is still left depends on the reduction techniques, for example, in NIRISS data this correlation comes from removing the $1/f$ noise of the detector after fitting the ramp, and removing it before leaves an almost diagonal covariance \citep{Radica2026}.

When the correlated noise is considered as independent, the atmospheric model can fit the spectrum well with the uncertainties related to its parameters being underestimated. \citet{IhKempton2021} found that the atmospheric model partly fits the correlated noise, for example as an apparent slope in the optical spectrum that changes the retrieved cloud and haze parameters. On average, this improves the goodness of fit, so the fit gives no warning, and the retrieved uncertainties should be treated as lower limits. Still, current analyses of the JWST data usually treat each channel's lightcurve as statistically independent \citep{Fortune2026}. Within the two-step analysis, the uncertainty of each depth can be inflated to account for noise correlated in time \citep{Sarkar2024} but this does not capture the correlation between channels. The covariance of the depths can be estimated from the residuals of the lightcurve fits \citep{Holmberg2023} or obtained by fitting all lightcurves together with a GP in time and wavelength. \citet{Fortune2024}, who developed the second method, also showed that fitting each channel separately performs poorly when the noise is correlated in wavelength. A GP can also be added to the retrieval to absorb correlated residuals in the spectrum \citep{Rotman2025}. These methods either fix the covariance before the atmosphere is fitted or estimate it from the spectrum after the time axis has been removed. In the spectrum, any shared error that moves a group of depth points together can look like a change of the atmosphere or of the offset between data sets. But in the lightcurves, the same error is a variation in time that appears in many channels at once. The effect of correlated noise on retrievals has been studied by adding noise to the spectrum \citep{IhKempton2021,Rotman2025} and by adding it to simulated optical lightcurves and fitting a simple model of the spectrum \citep{Fortune2024}. For JWST lightcurves and a retrieval of chemical abundances, it has not been tested whether the retrieved uncertainties are correct when the shared noise is ignored or removed with the usual correction techniques.

The direct fitting of atmosphere to the lightcurves avoids the intermediate spectrum, so the shared noise can be modelled right where it exists, in time and across channels at once. \citet{Yip2020} and \citet{Changeat2024} developed such lightcurve retrievals and tested them on simulated data with independent noise. \citet{Fortune2024} fitted a simplified atmospheric model to ground-based lightcurves of WASP-31\,b together with their GP and \citet{Savel2026} retrieved the atmosphere from the G395H lightcurves of WASP-39\,b but removed the instrumental trends of each channel before the retrieval. None of these works fitted a radiative-transfer retrieval to real JWST lightcurves with the noise shared between channels modelled in the same fit.

We present LightCurve-aware Atmospheric Retrieval (\licar{}) which fits a free-chemistry atmosphere directly to the spectroscopic lightcurves of one or several JWST data sets, together with the instrumental trends and a model of the noise shared between channels. With simulated NIRSpec G395H lightcurves that contain known shared noise, we tested whether the uncertainties of \licar{} and of the traditional two-step analysis are correct for three models of this noise. We then applied both analyses to the NIRSpec G395H, G140H, and PRISM transits of WASP-39\,b. The method and the data are described in Sects.~\ref{sec:method} and \ref{sec:data}, the simulations in Sect.~\ref{sec:validation}, and the application in Sect.~\ref{sec:application}. We discuss the results in Sect.~\ref{sec:discussions} and conclude in Sect.~\ref{sec:conclusions}.

\section{Retrieving the atmosphere from the lightcurves}
\label{sec:method}
\licar{} brings the atmospheric retrieval closer to the observations by fitting the time-resolved flux measurements directly. For each trial set of atmospheric parameters, we calculate a transmission spectrum. Then, we use the predicted depth in each wavelength channel of the spectrum to generate the corresponding transit lightcurve. This way, the likelihood is evaluated on the measured fluxes $y(\lambda,t)$ across wavelength and time simultaneously.

\begin{figure}
  \centering
  \includegraphics[width=0.8\columnwidth]{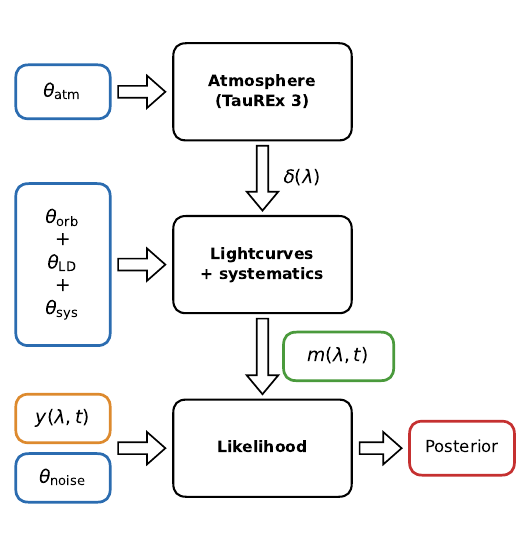}
  \caption{\licar{}. The atmospheric parameters $\boldsymbol{\theta}_\mathrm{atm}$ give the transmission spectrum $\delta(\lambda)$, which together with the orbital ($\boldsymbol{\theta}_\mathrm{orb}$), limb-darkening ($\boldsymbol{\theta}_\mathrm{LD}$), and systematics ($\boldsymbol{\theta}_\mathrm{sys}$) parameters gives the model lightcurves $m(\lambda,t)$ of all channels. The likelihood compares them with the measured fluxes $y(\lambda,t)$ for a given noise model ($\boldsymbol{\theta}_\mathrm{noise}$). Blue: model parameters; orange: data; green: model; red: joint posterior of all sampled parameters. In this work we sampled the time of mid-transit and kept the other orbital parameters and $\boldsymbol{\theta}_\mathrm{LD}$ fixed.}
  \label{fig:schematic}
\end{figure}

Since \licar{} computes the complete lightcurve of every channel for each trial, one can make any quantity of the model a free parameter of the same fit, and its uncertainty could then be propagated in the atmospheric posterior (Fig.~\ref{fig:schematic}). In this work, we sampled the atmospheric parameters, together with the time of mid-transit of each visit, the depth offsets between data sets, the instrumental trends, the amplitude of the shared flux variations, and the noise parameters. We fixed the orbital period, $a/R_\star$, the inclination, the eccentricity, the stellar parameters, and the limb-darkening coefficients. The orbit of WASP-39\,b is well determined from earlier transit observations, and the limb-darkening coefficients were computed from stellar models (described below). We fixed the same quantities (at the same values) in a traditional two-step analysis described at the end of this section, so that both analyses use the same transit geometry. The price we pay for fixing them is that the uncertainties of these quantities are not propagated in either analysis.

For each trial set of atmospheric parameters, we computed the transmission spectrum with \taurex{}~3 \citep{AlRefaie2021}. The atmosphere is divided into 40 layers between $1$ and $10^{6}$\,Pa. Its temperature is based on the analytic profile of \citet{Guillot2010}. We sampled the irradiation temperature $T_\mathrm{irr}$ and kept the remaining parameters of the profile at the default values of \taurex{} (Appendix~\ref{app:priors}). In this work we used free chemistry, so the volume mixing ratios of a chosen set of absorbers are sampled and fixed to constant with altitude. The rest of the atmosphere is H$_2$ and He with He/H$_2=0.172$. The molecular absorption is computed from cross-sections at a resolving power of $R=50\,000$ along with collision-induced absorption of H$_2$--H$_2$ \citep{Abel2011} and H$_2$--He \citep{Abel2012} from the HITRAN database \citep{Richard2012} and Rayleigh scattering. The clouds are represented by a grey, optically thick deck at a sampled pressure $P_\mathrm{cloud}$. We also sampled the planetary radius at a reference pressure of 10\,bar while the planetary mass and the stellar radius are fixed. The spectrum was computed on the native $R=50\,000$ grid of the cross-sections over the wavelength range of the data. The absorbers, line lists, and planetary and stellar parameters used for WASP-39\,b are given in Sect.~\ref{sec:application}.

However, the data are not a spectrum at $R=50\,000$ but lightcurves in a few hundred spectroscopic channels. Therefore, we averaged the model spectrum $\delta(\lambda)$ over the wavelength interval $[\lambda_j^{-},\lambda_j^{+}]$ of each channel $j$,

\begin{equation}
  \delta_j = \frac{1}{\lambda_j^{+}-\lambda_j^{-}}\int_{\lambda_j^{-}}^{\lambda_j^{+}}
  \delta(\lambda;\boldsymbol{\theta}_\mathrm{atm})\,\mathrm{d}\lambda .
  \label{eq:binning}
\end{equation}

We evaluated this integral numerically on the native grid, as the average of the native-resolution depths within the channel and weighted by their wavelength spacing. It is a simple average in wavelength and we did not apply any weighting by the instrument throughput or the stellar flux within the channel. Then the channel depth $\delta_j$ sets the radius ratio of the transit model, $R_\mathrm{p}/R_\star=\sqrt{\delta_j+\Delta_c}$, where $\Delta_c$ is the depth offset of data set $c$ introduced below. We computed the transit lightcurve with \texttt{batman} \citep{Kreidberg2015} for fixed orbital parameters. Limb darkening follows the four-parameter non-linear law, with coefficients for each channel computed with \texttt{ExoTiC-LD} \citep{Grant2024} from MPS-ATLAS stellar models \citep{kostogryz2022stellar,kostogryz2023mps} for the
parameters of the host star using the throughput of each instrument mode. Each data point is an average over a time bin, so the model is averaged over the bin width with seven sub-samples. Finally, the model of each visit is shifted in time by a sampled offset $\Delta t_v$ of the mid-transit time.

The lightcurve measured with JWST is actually the planetary transit multiplied by the response of the instrument. The two have to be separated before the depth can be used for the further steps. In the standard two-step approach this separation is done channel by channel, before the atmosphere is considered. In \licar{} it is done in the same fit as the atmosphere. We modelled the flux of channel $j$ at time $t$ in data set $c$ as

\begin{equation}
  m_{jt} = \alpha_j \, T\!\left(t-\Delta t_v;\; \delta_j+\Delta_c,\; u_j\right)\,
  B_c(t)\,\left[1 + \gamma_c\, r_c(t)\right],
  \label{eq:lcmodel}
\end{equation}
where $T$ is the transit model that we described above with limb-darkening coefficients $u_j$, and $\alpha_j$ is the out-of-transit flux level of the channel. A data set here is the lightcurves of one detector of one instrument mode in one visit. The depth offset $\Delta_c$ absorbs a constant difference in depth between data sets which is measured relative to a reference data set which can come from systematics that are based on the detector or from changes of the star between visits. $B_c(t)$ describes the settling of the detector at the start of an observation which we modelled as a single exponential ramp,

\begin{equation}
  B_c(t) = 1 + A_c\, \mathrm{e}^{-(t-t_\mathrm{start})/\tau_c} ,
  \label{eq:ramp}
\end{equation}
with free amplitude $A_c$ and time-scale $\tau_c$. The ramp is the same in every channel of a data
set. So, it is also part of the shared flux variations described next. Now if we remove these with
a template built from the white-light lightcurve, such a template will already contain the ramp and
thus $B_c$ will become redundant. $B_c$ is needed when the shared variations are instead treated as correlated noise.

Only the flux level $\alpha_j$ belongs to a single channel. The other parameters of Eq.~(\ref{eq:lcmodel}) are related to the instrument and the visit and are therefore common to all channels i.e. the ramp (where used), one template amplitude, and one depth offset for each data set and one time shift $\Delta t_v$ for each visit. In the traditional two-step analysis, each channel has its own trend and its own template amplitude, fitted to that channel alone and the mid-transit time is fixed. In \licar{}, each common parameter is constrained by all channels at once and its uncertainty is transferred into each transit depth and from there into the atmosphere.

In JWST spectroscopic lightcurves, a large part of the systematic variation is common to all channels. For example, change of flux in time which is caused by pointing jitter and drifts of the detector. It is called the common mode. We described it with a template built from the data itself. We fitted the white-light lightcurve $W_c(t)$ of each data set, the weighted mean of its channels, with a transit model, an exponential ramp, and a linear trend. Then, we divided $W_c$ by only the fitted transit, $W_c^\mathrm{tr}$, and used

\begin{equation}
  r_c(t) = \frac{W_c(t)}{W_c^\mathrm{tr}(t)} - 1
  \label{eq:cm}
\end{equation}
as a template that contains every time variation of the white light without the transit but including the ramp and the trend. This is the idea of the divide-white method of \citet{Stevenson2014}. In Eq.~(\ref{eq:lcmodel}) the template is scaled by a free amplitude $\gamma_c$, one per data set. Before the sampling, the template is computed once and is used as exact. Only the amplitude of the template is fitted with the atmospheric parameters. Since it is only one time series with the same fractional amplitude in every channel, it can remove a variation which is shared by all channels but it cannot remove the noise that changes from one channel to another. The template also contains the noise of the white-light lightcurve which is smaller than that of a single channel by about the square root of the number of channels but is common to all of them. One should note that the errors in the fitted white-light transit, in its depth, timing, or limb darkening, can remain in $r_c$. Treating the template as exact ignores both this noise and these errors.

Another way is to treat the shared variation as correlated noise of unknown shape and to marginalise over it. Then, we can write the data as

\begin{equation}
  y_{jt} = \hat m_{jt}\,\left[1+f(t)\right] + \epsilon_{jt} ,
  \label{eq:gpmodel}
\end{equation}
where $\hat m_{jt}$ is the model of Eq.~(\ref{eq:lcmodel}) without the template term i.e. the transit multiplied by the ramp $B_c$; $f(t)$ is a small fractional change of the flux that is shared by all the channels; $\epsilon_{jt}$ is noise that is independent between channels and between time steps. We did not fit $f(t)$ point by point. Instead we used a GP which only tells us how strongly $f$ varies and over what time-scales, and we averaged over every $f(t)$ which agrees with that description. For data set $c$, the
covariance between channel $j$ at time $t$ and channel $k$ at time $u$ becomes

\begin{equation}
  \mathrm{Cov}\left(y_{jt},y_{ku}\right) = s_c^2\sigma_{jt}^2\,\delta_{jk}\delta_{tu}
  + \hat m_{jt}\,\hat m_{ku}\,K_c(t,u) .
  \label{eq:gp}
\end{equation}

The first term is the independent noise, where $\sigma_{jt}$ are the pipeline uncertainties and $s_c$ is their scale factor (defined below). The second term is the shared variation. It correlates any two data points, whether they are in the same channel or not, by an amount that depends on how far apart in time they are, as set by the kernel

\begin{equation}
  K_c(t,u) = \sigma_\mathrm{gp}^2\left(1+\frac{\sqrt{3}|t-u|}{\rho}\right)
  \mathrm{e}^{-\sqrt{3}|t-u|/\rho} + \sigma_\mathrm{w}^2\,\delta_{tu} .
  \label{eq:kernel}
\end{equation}

The first part of the kernel is a Mat\'ern-3/2 function. With this term, the shared variation can drift smoothly with an amplitude $\sigma_\mathrm{gp}$, and remain correlated over a time-scale $\rho$, like the slow drifts of the detector do. The second term adds shared variations with an amplitude $\sigma_\mathrm{w}$ that are uncorrelated from one time step to the next i.e. they are common to all channels but too fast for the smooth term to follow. The three hyperparameters $\sigma_\mathrm{gp}$, $\rho$, and $\sigma_\mathrm{w}$ are sampled for each data set together with the atmosphere, so that how much shared noise there is and on which time-scales is decided by the data.

If it were evaluated directly, this likelihood would require inverting a covariance matrix with one row for every data point of a data set, of order $10^4$. But because $f(t)$ enters every channel in the same way, this is not necessary. Everything the data say about $f(t)$ is contained in the weighted mean of the residuals over channels,

\begin{equation}
  \hat f(t) = \frac{\sum_j \hat m_{jt}\left(y_{jt}-\hat m_{jt}\right)/\left(s_c^2\sigma_{jt}^2\right)}
  {\sum_j \hat m_{jt}^2/\left(s_c^2\sigma_{jt}^2\right)} ,
  \label{eq:fhat}
\end{equation}
and what remains after removing it does not depend on $f$. Therefore, the likelihood is the same as the independent-noise likelihood of Eq.~(\ref{eq:like}) below along with a correction, in which the independent-noise likelihood of the single time series $\hat f(t)$ is replaced by its GP likelihood. We evaluated this correction with \texttt{celerite2} \citep{ForemanMackey2017} and its approximation of the Mat\'ern-3/2 kernel. In $\hat m_{jt}$, the flux level $\alpha_j$ of each channel is set to the best fit value of the channel under independent noise.

Just like the template this GP description also uses the assumption that the shared variation has the same fractional amplitude in every channel. In Sect.~\ref{sec:validation} we show that this assumption limits both the template and the GP and that letting each channel respond to the shared variation with its own strength removes most of the problem. In this generalisation, Eq.~(\ref{eq:gpmodel}) becomes

\begin{equation}
  y_{jt} = \hat m_{jt}\left[1+\sum_i a_{ji} f_i(t)\right] + \epsilon_{jt} ,
  \label{eq:gpload}
\end{equation}
a sum of a few shared time series $f_i(t)$, each a GP with its own kernel of the form of Eq.~(\ref{eq:kernel}) and its own hyperparameters. The loading $a_{ji}$ is the factor by which the shared series $f_i(t)$ is multiplied in channel $j$; Eq.~(\ref{eq:gpmodel}) is the case of a single series with $a_{j1}=1$ in every channel (equal loadings). Shared systematics in JWST data need not have the same amplitude in every channel (Sect.~\ref{sec:intro}). The flux step caused by the tilt of a mirror segment in the G395H observation of WASP-39\,b even has opposite signs in different pixels \citep{Sarkar2024}. Before the sampling, the loadings and the number of series are estimated once, from the residuals of a fit with independent noise, as described in Sect.~\ref{sec:validation}.

For the noise of each data set we multiplied the pipeline uncertainties by a free factor $s_c$. With independent noise, the log-likelihood of data set $c$ is then

\begin{equation}
  \ln\mathcal{L}_c = -\frac{1}{2}\sum_{j,t}\frac{\left(y_{jt}-m_{jt}\right)^2}{s_c^2\sigma_{jt}^2}
  - \sum_{j,t}\ln\left(s_c\sigma_{jt}\right),
  \label{eq:like}
\end{equation}
and with the GP it is the Gaussian likelihood of the covariance in Eq.~(\ref{eq:gp}). The total log-likelihood is the sum over data sets. If we sampled the normalisation
$\alpha_j$ of every channel, it would have added several hundred parameters, so for each trial model we set it to its maximum-likelihood value,

\begin{equation}
  \hat\alpha_j = \frac{\sum_t y_{jt}\,\tilde m_{jt}/\sigma_{jt}^2}{\sum_t \tilde m_{jt}^2/\sigma_{jt}^2},
  \label{eq:alpha}
\end{equation}
where $\tilde m_{jt}$ is Eq.~(\ref{eq:lcmodel}) with $\alpha_j=1$. One should note that the normalisations (flux levels) are therefore optimised (not marginalised), and the posterior and evidence we report are conditional on this choice. Under the GP, $\alpha_j$ keeps its white-noise value and is not re-optimised.

We sampled the posterior with the nested sampling algorithm \texttt{MultiNest} \citep{Feroz2009}, through \texttt{PyMultiNest} \citep{Buchner2014}, with 300 live points. The priors are listed in Appendix~\ref{app:priors}. The atmospheric priors are wide. In the fits of G395H alone, the priors of the instrumental parameters are wide as well. In the fit of all three data sets, they are boxes centred on values from preliminary fits or on their expected values, 14 to 60 times wider than the 68\% intervals of the resulting posteriors. The exception is the time-scale of the ramp of the G395H detector NRS1, which is not constrained because the amplitude of this ramp is consistent with zero (Appendix~\ref{app:posteriors}). This limits the prior volume and the sampling time, and does not touch the atmospheric priors. The cost of one likelihood evaluation is dominated by the radiative transfer on the native $R=50\,000$ grid, and therefore grows with the wavelength range of the data. The number of free parameters and the computing cost of the WASP-39\,b fits are given in Sect.~\ref{sec:application}. We compared the results of \licar{} with the traditional two-step analysis of the same lightcurves to see how the result changes (Appendix~\ref{app:twostep}).

A \licar{} fit returns posterior samples of the atmospheric and other parameters and an estimate of the Bayesian evidence, both conditional on the fixed and optimised quantities stated above. It also returns the residual cube, the data minus the best-fitting model in units of the uncertainties, which shows what the model misses in time and wavelength together. For display purpose only, we also computed a spectrum by refitting the depth of each channel with the nuisance parameters at their best-fitting values. This spectrum is not an independent measurement and we did not fit it.

\section{Data}
\label{sec:data}

We decided to apply \licar{} to the hot Saturn WASP-39\,b. Its transmission spectrum has been measured with several JWST instruments and reduced independently by many teams, so the atmosphere is well constrained and a benchmark spectrum exists \citep{Carter2024}. So, our new method can be judged against established results. WASP-39\,b has been observed with several NIRSpec modes in different visits which helped us in testing the joint fit of data sets with their own systematics and depth offsets. And these data contain the shared systematics that motivate \licar{} such as residual 1/$f$ noise, a ramp at the start of the observation and, in G395H, a tilt event of a mirror segment.

We used three transits observed with the JWST Near Infrared Spectrograph (NIRSpec) in its bright-object time-series mode (Table~\ref{tab:data}). The PRISM and G395H transits were obtained in July 2022 by the Early Release Science programme 1366 \citep{Bean2018} and first analysed by \citet{Rustamkulov2023} and \citet{Alderson2023}. The G140H transit was obtained in August 2025 by programme 8017 \citep{Welbanks2025prop}. G140H and G395H each fall on two detectors, NRS1 and NRS2. So these are actually five data sets in the sense of Sect.~\ref{sec:method}. G395H should be considered as our main data set because the tests on real lightcurves in Sect.~\ref{sec:validation} and the first fits in Sect.~\ref{sec:application} use it only. G140H and PRISM were used to extend its coverage of 2.9--5.2\,$\mu$m. G140H adds the water bands at 1.15 and 1.4\,$\mu$m and PRISM adds the range between 2.1 and 2.9\,$\mu$m. We used PRISM only above 2.1\,$\mu$m, because WASP-39 saturates the detector at ${\sim}0.63$--$2.06\,\mu$m \citep{Carter2024}. That is why the fits cover 0.98--5.29\,$\mu$m, with gaps at 1.31--1.35 and 1.83--2.13\,$\mu$m.

\begin{table*}
  \caption{Data sets.}
  \label{tab:data}
  \centering
  \begin{tabular}{lcccccccccc}
    \hline\hline
    Data set & Prog. & Date & $N_\mathrm{int}$ & $t_\mathrm{int}$ (s) & Binned & Steps & Channels &
    $\lambda$ ($\mu$m) & $\lambda/\Delta\lambda$ & Pipeline \\
    \hline\noalign{\smallskip}
    G140H NRS1 & 8017 & 2025-08-02 & 1288 & 18.9 & 16 & 80 & 140 & 0.98--1.31 & 410--550 & 3.0.0 \\
    G140H NRS2 & 8017 & 2025-08-02 & 1288 & 18.9 & 16 & 80 & 203 & 1.35--1.83 & 570--790 & 3.0.0 \\
    PRISM      & 1366 & 2022-07-10 & 21\,500 & 1.13 & 230 & 93 & 100 & 2.13--5.29 & 40--240 & 2.0.1 \\
    G395H NRS1 & 1366 & 2022-07-30 & 465 & 63.1 & 5 & 90 & 123 & 2.88--3.72 & 420--550 & 1.20.2 \\
    G395H NRS2 & 1366 & 2022-07-30 & 465 & 63.1 & 5 & 90 & 203 & 3.82--5.17 & 570--790 & 1.20.2 \\
    \noalign{\smallskip}\hline
  \end{tabular}
  \tablefoot{Prog. is the JWST programme; $N_\mathrm{int}$ the number of integrations; $t_\mathrm{int}$ the effective integration time; `Binned' the number of consecutive integrations averaged into one time step; ``Steps'' the resulting number of time steps; ``Channels'' the number of spectroscopic channels used in the fits (the \licar{} fits of G395H alone use 125 and 204 channels); ``Pipeline'' the version of the JWST pipeline that produced the files we used. The first 15 integrations of G395H were dropped.}
\end{table*}

\licar{} evaluates the likelihood on the measured fluxes $y(\lambda,t)$ (Sect.~\ref{sec:method}). Its input is a cube of flux in wavelength and time and not a spectrum. We built this cube from the time series of extracted spectra (\texttt{x1dints}), which contain one calibrated spectrum per integration. These are produced by the standard JWST Science Calibration Pipeline \citep{Bushouse2023} and we retrieved them from the Mikulski Archive for Space Telescopes (MAST).

For the spectra of the G395H and G140H detectors, we binned 10 pixels into a channel and 3 pixels into a channel for the PRISM spectrum. In time, we took an average of consecutive integrations of 4.3--5.3\,min into one step. We found that such an average keeps the number of data points manageable while still sampling ingress and egress with several points and we propagated the pipeline uncertainties to the binned points. Each channel was divided by its median flux. In total, the fits used 769 channels and about $6.6\times10^4$ data points.

During the transit that was recorded with the G395H instrument, there was a mirror tilt event which produced a wavelength-dependent step in the flux about 12\,min after mid-transit \citep{Alderson2023}. We corrected it before the retrieval step. In each channel, we multiplied the flux after the step by the ratio of the median out-of-transit flux before and after it (a median correction of 3600\,ppm on NRS1 and 2200\,ppm on NRS2). The out-of-transit window used for this estimate includes about 20\,min of the transit, which biases the correction by $-150$\,ppm (NRS1) and $-350$\,ppm (NRS2) in the median, and differently from channel to channel. Both \licar{} and the traditional two-step approach use the same corrected lightcurves, but the bias affects the absolute G395H results and may affect the two approaches differently. Fitting the step together with the atmosphere, as several of the reductions of \citet{Alderson2023} did for the transit alone, would remove this bias. We tested this for G395H alone, with both analyses (Sect.~\ref{sec:application}).

We also gave zero weight to 41 points (0.04--0.09\% of each data set) that deviate by more than $8\sigma$ from a fit to their channel. Each one of them looks like a loss of flux in a few adjacent pixels during a single integration. In G395H, most of them follow a large cosmic-ray event in the previous integration, and they are not flagged in the extracted spectra. Although few, when we kept them, these points dominated the residuals of G395H. With them, the fitted noise scale factors $s_c$ were 2.75 (NRS1) and 1.72 (NRS2) and without them, they were close to 1.

\begin{figure*}
  \centering
  \includegraphics[width=\textwidth]{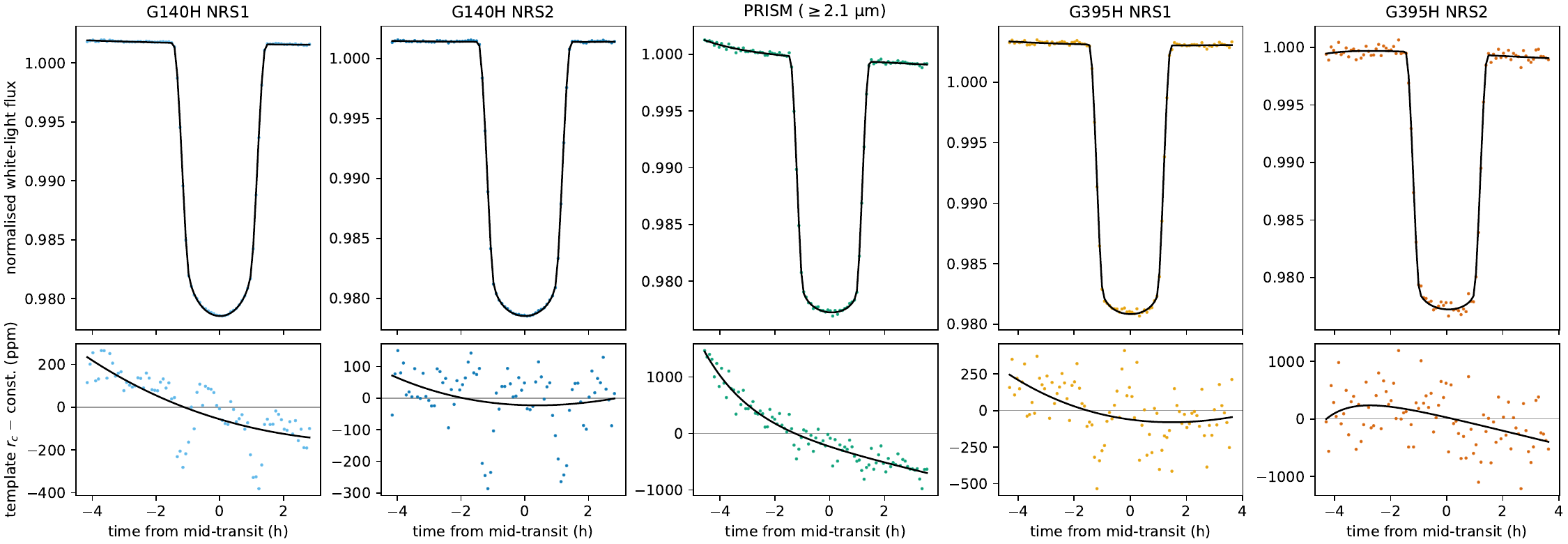}
  \caption{White-light lightcurves of the five data sets. Top: normalised flux with the fitted transit, ramp, and trend. Bottom: the template $r_c$ (Eq.~(\ref{eq:cm})) minus a constant with the fitted ramp and trend.}
  \label{fig:white}
\end{figure*}

In Fig.~\ref{fig:white} , we show the white-light lightcurve of each data set and its template $r_c$ (Eq.~(\ref{eq:cm})). The strongest ramp is seen in the PRISM data and the largest scatter is in the G395H NRS2 data. In G140H, the template has dips of 200--300\,ppm at ingress and egress. These dips are not instrumental. The fitted white-light transit, with its fixed limb darkening and orbit, does not match the data there and this mismatch is carried into the template (Sect.~\ref{sec:method}).

\section{Validation}
\label{sec:validation}

We first tested whether fitting the lightcurves directly constrains the atmosphere better than fitting the spectrum when the noise covariance is known. We then tested which of the noise treatments of Sect.~\ref{sec:method} give correct error bars when the covariance must be estimated from the data. We used 500 noise realisations for \licar{} and 300 for the two-step analysis, with every fit linearised around the true parameters, and compared the results with full retrievals after injecting shared noise into the real G395H lightcurves.

We simulated the G395H lightcurves of both detectors (Sect.~\ref{sec:data}). The true model is the \licar{} model at the posterior median of the fit to the real data with independent noise (Sect.~\ref{sec:application}) with the depth offset set to zero. Its water abundance is $\log_{10}X_\mathrm{H_2O}=-4.06$. Each simulated data set is this model plus noise. The noise is based on the pipeline uncertainties $\sigma_{jt}$ of the real data, multiplied by the fitted $s_c$. We used three kinds of noise.
\begin{enumerate}
  \item W is white noise which is independent between channels and time steps.
  \item S1 is the white noise, plus one time series $f(t)$ added to every channel of a detector with one independent series for each detector. The series has a $1/\nu$ (pink) power spectrum and unit standard deviation. In each channel it is scaled by a factor $k$ times the median uncertainty of that channel, so the shared variation is larger in the noisier channels and does not have the same fractional amplitude everywhere.
  \item S2 is S1 plus a second series of the same kind. Its amplitude is the same as that of S1 but we multiplied it by a factor that changes linearly from $-1$ to $+1$ across the detector, so each detector has two independent patterns of shared noise.
\end{enumerate}

\begin{figure*}
  \centering
  \includegraphics[width=0.65\textwidth]{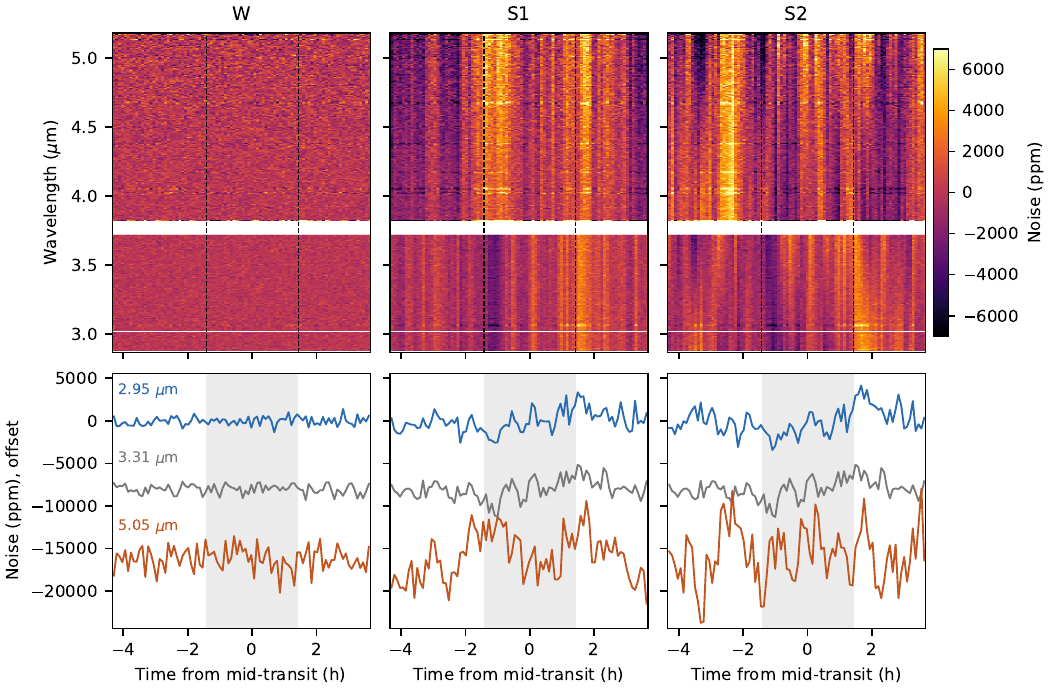}
  \caption{The first realisation of each simulated noise model on the G395H data of both detectors, with the shared noise at the strong level ($k=2$). Top: the noise added to every channel and time step. Bottom: the noise in three example channels (offset for clarity). The dashed lines (top) and the grey band (bottom) mark the start and end of the transit. W is white noise.}
  \label{fig:noise}
\end{figure*}

We used two levels of the shared noise. For the real level, we chose $k$ so that the residuals of the fit with independent noise have the same largest singular value as those of the real G395H data (weighted by the uncertainties), which gives $k=0.33$ for NRS1 and 0.65 for NRS2. For the strong level, we used $k=2$, three to six times the real level. Then, the shared noise has a standard deviation of about 190 and 610\,ppm per time step at the real level, and 1100 and 1900\,ppm at the strong level, for NRS1 and NRS2. In the real G395H data we find only one shared pattern per detector, as in S1 (Sect.~\ref{sec:application}), so S2 is a harder test case than our application to WASP-39\,b. In Fig.~\ref{fig:noise}, we show the first realisation of each kind of noise at the strong level.

Close to the truth, the model depends almost linearly on its parameters. We computed the derivatives of the model with respect to the atmospheric parameters, the mid-transit time, the ramp, and the depth offset by finite differences around the truth. The flux levels $\alpha_j$ enter linearly anyway. Each fit then becomes a generalised least-squares problem, which can be solved for thousands of noise realisations. This is the same linear approximation that is used to forecast the uncertainties of retrievals for JWST observations \citep{Batalha2017} and to compute the covariance of transit depths fitted to JWST lightcurves \citep{Holmberg2023}. For noise with zero mean, a linear estimate is unbiased on average. Therefore the question is if the quoted uncertainty $\sigma_{\hat\theta}$ of an estimate $\hat\theta$ matches its scatter between realisations or not. For each realisation we computed

\begin{equation}
  z = \frac{\hat\theta-\theta_\mathrm{true}}{\sigma_{\hat\theta}} .
  \label{eq:z}
\end{equation}

If the error bars are correct i.e. $\sigma_{\hat\theta}$ is close to the actual scatter of $\hat\theta$ around $\theta_\mathrm{true}$, $z$ has a standard deviation of one and $|z|<1$ in 68\% of the realisations. We calculated the root-mean-square (rms) error of $\hat\theta$ which tells how close the estimate is to the truth (independent of the uncertainty). For the fit to the real G395H data with independent noise (Sect.~\ref{sec:application}), the linearised uncertainties are 0.46\,dex for water and 105\,K for $T_\mathrm{irr}$, against 0.54\,dex and 104\,K for the half-widths of the 68\% intervals from \texttt{MultiNest}. For the other abundances and the cloud pressure, the \texttt{MultiNest} intervals are 1.2--1.5 times wider. Their posteriors are asymmetric, with a long tail on one side, whereas a linear model can only produce symmetric, Gaussian uncertainties around a single solution. For the same reason, the linearisation cannot reproduce the two separate solutions for water that appear in the real G395H data (Sect.~\ref{sec:application}), so it cannot test whether noise moves a retrieval from one solution to the other.

We compared the following ways of fitting the same simulated data set. All of them include the depth offset between the two detectors.
\begin{enumerate}
  \item For \licar{} with independent noise, we used the likelihood of Eq.~(\ref{eq:like}) and refitted the noise scale $s_c$ of each detector to the residuals.

  \item For the two-step analysis, we extracted the spectrum as in Sect.~\ref{sec:method} and fitted the linearised atmospheric model to it, assuming independent depth uncertainties.

  \item For \licar{} with the template, we built the template from the white lightcurve of each simulated data set, as in Sect.~\ref{sec:method}.

  \item For \licar{} with the GP, we tested both equal and learned loadings (Eq.~(\ref{eq:gpload})). Unlike in the full G395H retrievals, we fixed the GP hyperparameters at their best-fitting values for each realisation. For the learned loadings, we estimated the loadings and the number of shared series from the residuals of the fit with independent noise, divided by their uncertainties. Pure white noise also produces patterns in these residuals, but their singular values rarely exceed about $\sqrt{N_\mathrm{ch}}+\sqrt{N_t}$ \citep{Marcenko1967,Geman1980}. We kept up to three patterns whose singular values exceed this limit by at least 5\%.

 \item For the fits that know the noise, we gave \licar{} the true covariance of the injected noise. The two-step analysis instead needs the covariance of the fitted depths. We estimated it by repeating the first step on 150 other simulated data sets, keeping the four leading principal components of the depth errors and the independent scatter of each channel. Neither fit is possible for a real observation, which provides only one realisation of the noise.

\end{enumerate}

\begin{table*}
  \caption{Calibration and precision of $\log_{10}X_\mathrm{H_2O}$ in the simulations.}
  \label{tab:validation}
  \centering
  \small
  \setlength{\tabcolsep}{2.3pt}
  \begin{tabular}{lccccccccccccccc}
    \hline\hline
    & \multicolumn{3}{c}{W} & \multicolumn{6}{c}{S1} & \multicolumn{6}{c}{S2} \\
    \cmidrule(lr){2-4}\cmidrule(lr){5-10}\cmidrule(lr){11-16}
    & & & & \multicolumn{3}{c}{real} & \multicolumn{3}{c}{strong} & \multicolumn{3}{c}{real} & \multicolumn{3}{c}{strong} \\
    \cmidrule(lr){5-7}\cmidrule(lr){8-10}\cmidrule(lr){11-13}\cmidrule(lr){14-16}
    Fit & std($z$) & $|z|<1$ & rms & std($z$) & $|z|<1$ & rms & std($z$) & $|z|<1$ & rms & std($z$) & $|z|<1$ & rms & std($z$) & $|z|<1$ & rms \\
    \hline\noalign{\smallskip}
    \licar{}, true covariance & 0.98 & 0.68 & 0.45 & 1.02 & 0.67 & 0.48 & 1.01 & 0.69 & 0.48 & 0.97 & 0.71 & 0.49 & 0.96 & 0.71 & 0.50 \\
    Two-step, covariance from 150 realisations & 1.06 & 0.64 & 0.49 & 1.02 & 0.65 & 0.48 & 1.02 & 0.64 & 0.48 & 1.27 & 0.59 & 0.63 & 1.06 & 0.62 & 0.55 \\
    \addlinespace
    \licar{}, independent noise & 0.98 & 0.68 & 0.45 & 1.08 & 0.63 & 0.55 & 1.26 & 0.61 & 1.10 & 1.45 & 0.51 & 0.76 & 2.85 & 0.28 & 2.86 \\
    Two-step, independent depths & 0.99 & 0.67 & 0.49 & 1.16 & 0.58 & 0.58 & 2.21 & 0.36 & 1.10 & 1.71 & 0.46 & 0.87 & 4.63 & 0.18 & 3.06 \\
    \licar{}, template & 0.99 & 0.67 & 0.45 & 1.17 & 0.59 & 0.55 & 1.90 & 0.41 & 1.05 & 1.59 & 0.47 & 0.77 & 3.95 & 0.22 & 2.84 \\
    \licar{}, GP, equal loadings & 0.99 & 0.67 & 0.45 & 1.18 & 0.59 & 0.55 & 1.97 & 0.40 & 0.97 & 1.61 & 0.46 & 0.77 & 4.19 & 0.21 & 2.80 \\
    \licar{}, GP, learned loadings & 0.98 & 0.68 & 0.45 & 1.09 & 0.64 & 0.50 & 1.12 & 0.61 & 0.52 & 1.30 & 0.56 & 0.60 & 1.39 & 0.54 & 0.70 \\
    \noalign{\smallskip}\hline
  \end{tabular}
  \tablefoot{W, S1, and S2 are the white noise and the two kinds of shared noise described in the text, with the shared noise at the level of the real data (real) or three to six times higher (strong). For each case, the table gives the standard deviation of $z$ (Eq.~(\ref{eq:z})), the fraction of realisations with $|z|<1$ (0.68 for correct error bars), and the rms error in dex. All fits include the depth offset between the two detectors. The first two rows use the true noise covariance or one estimated from many realisations, neither of which is available for real data. With 500 realisations (300 for the two-step analysis), the statistical uncertainty is about 3\% (4\%) for std($z$) and 0.02 (0.03) for the fraction with $|z|<1$.}
\end{table*}

Table~\ref{tab:validation} lists the results for the water abundance. When we only have the white noise, every fit has correct error bars, with std($z$) between 0.98 and 1.06. All reach the same precision, 0.45--0.49\,dex. With shared noise and the true covariance, \licar{} again has correct error bars at both levels, with a precision of 0.48--0.50\,dex, almost that of the white-noise case. The two-step analysis with the covariance estimated from 150 realisations has correct error bars and the same precision for S1 at both levels and for S2 at the strong level. For S2 at the real level its std($z$) is 1.27 and its rms error 0.63\,dex, so in this case 150 realisations do not give a good enough estimate of the covariance. If the noise is known, the spectrum therefore carries almost the same information about the atmosphere as the lightcurves, and fitting the lightcurves directly gains little in these linearised tests.

When the shared noise is treated as independent, both approaches become overconfident but the two-step analysis more so. For S1 at the real level, the difference is small. Here std($z$) is 1.08 for \licar{} and 1.16 for the two-step analysis, and 58\% of the two-step realisations have $|z|<1$. At the strong level, \licar{} and the two-step analysis have the same rms error, 1.10\,dex, but std($z$) is 1.26 for \licar{} and 2.21 for the two-step analysis so the two-step error bars are 1.8 times smaller for the same actual error. With S2, std($z$) is 1.45 and 1.71 at the real level and 2.85 and 4.63 at the strong level, where the rms error is about six times that of the fits that know the noise. The two-step analysis also fits a template coefficient in each channel. Compared with \licar{} with the template, std($z$) is the same for S1 at the real level (1.17 and 1.16) and smaller for \licar{} in the other three cases (1.90 against 2.21, 1.59 against 1.71, and 3.95 against 4.63). And one cannot catch this problem by looking at the fit of the spectrum alone because the median $\chi^2_\nu$ of the two-step fits is close to 1 at the real level (0.96 for S1 and 0.99 for S2) and only moderately above 1 at the strong level (1.36 and 1.17). The reason is that the shared noise moves the depths of a whole detector up or down together (by about one to one and a half depth uncertainties for S1 at the real level) and the model can react to such a shift by simply changing its parameters. Of the additional error that the shared noise adds to the depths, 95\% or more can be reproduced in this way, so it mostly changes the fitted parameters instead of the residuals. Most of it goes into the depth offset, whose error bar is then 14 times too small for S1 at the real level and the rest mainly into abundances and the cloud pressure. \citet{IhKempton2021} also found that the goodness of fit of a retrieval does not reveal correlated noise in the spectrum and that the retrieved uncertainties are underestimated. Without the depth offset, both approaches fail much worse with std($z$) of 2.6--2.7 for \licar{} (from 2000 realisations) and 2.8--3.1 for the two-step analysis at the real level, and 4.9--5.4 and 8.4--10.2 at the strong level.

The template and the GP with equal loadings do not help either. Their error bars are even smaller than with independent noise, with std($z$) of 1.17 and 1.18 for S1 at the real level and up to 3.95 and 4.19 for S2 at the strong level, while their rms errors are almost unchanged. They model part of the shared variation and lower the noise level fitted to the rest, which narrows the error bars without any improvement on the estimates. With learned loadings, std($z$) drops to 1.09--1.12 for S1 and 1.30--1.39 for S2 at the two levels, and the rms error to 0.50--0.52 and 0.60--0.70\,dex, close to the fits that already know the noise. For S1 at the real level, independent noise already gives nearly correct error bars (std($z$) of 1.08), and the learned loadings reduce the rms error from 0.55 to 0.50\,dex, close to the 0.48\,dex of the fit with the true covariance. The number of shared series was chosen correctly in almost every realisation at both levels. It was none for W, one for S1, and two for S2. With none, the fit is identical to the one with independent noise. For S1, both GP fits have one shared series and differ only in their loadings, so it is the assumption that the shared variation has the same fractional amplitude in every channel that fails. For S2, the GP with learned loadings also has two shared series instead of one. With S2, the error bars with learned loadings are still somewhat small, and only 54--56\% of the realisations have $|z|<1$. The loadings and the hyperparameters are estimated from the same data set and then held fixed so their uncertainty is not propagated.

For all atmospheric parameters, the learned loadings likewise come closest to correct error bars, with std($z$) of 0.99--1.12 (S1) and 1.05--1.79 (S2) at the two levels. The two-step analysis with independent depths is overconfident for all of them at the strong level, with std($z$) of 1.15--4.63. For S1 at the real level, its error bars are correct for the radius, $T_\mathrm{irr}$, CO$_2$, and SO$_2$, with std($z$) of 0.96--1.01, but somewhat too small for water (1.16) and the cloud pressure (1.12). We also injected shared noise of type S1 at the strong level into the real G395H lightcurves, in two realisations and repeated the full retrievals with \texttt{MultiNest} (Appendix~\ref{app:injection}).

\section{Application to WASP-39\,b}
\label{sec:application}

The transmission spectrum of WASP-39\,b has absorption by Na, K, H$_2$O, CO, CO$_2$, and SO$_2$, with features muted by clouds \citep{Carter2024}. Both K and Na absorb below 0.98\,$\mu$m, where our data start. In the G395H spectrum alone, \citet{Alderson2023} detected CO$_2$ ($28.5\sigma$), H$_2$O ($21.5\sigma$), SO$_2$ ($4.8\sigma$), found no evidence of CH$_4$, and could not confirm CO, H$_2$S, or OCS, mainly because CO, H$_2$O, OCS, and the clouds absorb together between 4.6 and 5.1\,$\mu$m. CO was later detected in the same observation at the native resolution of the instrument \citep{Grant2023}. Thus, we only fitted H$_2$O, CO$_2$, and SO$_2$ with a grey cloud deck. This is the simplest model that contains the absorbers detected with high significance in the binned G395H spectrum. Their cross-sections are computed from the ExoMol line lists POKAZATEL for H$_2$O \citep{Polyansky2018}, UCL-4000 for CO$_2$ \citep{Yurchenko2020}, and ExoAmes for SO$_2$ \citep{Underwood2016}, at $R=50\,000$ \citep{Changeat2025xsec}. The stellar and planetary parameters are fixed close to the values of \citet{Mancini2018}, with $T_\mathrm{eff}=5485$\,K and $\log g=4.4$ (their spectroscopic values are $5485\pm50$\,K and $4.41\pm0.15$), $R_\star=0.93\,R_\odot$ ($0.939\pm0.019\,R_\odot$) and a planetary mass of $0.28\,M_\mathrm{J}$ ($0.281\pm0.031\,M_\mathrm{J}$). For the metallicity of the star we used $[\mathrm{Fe/H}]=-0.1$, between $-0.12\pm0.10$ \citep{Faedi2011} and $+0.01\pm0.09$ \citep{Mancini2018}. The orbit is circular with the period of 4.0552941\,d from \citet{Mancini2018}, the inclination of $87.83^\circ$ from \citet{Faedi2011}, and $a/R_\star=11.515$ from one of the G395H reductions of \citet[][their reduction 11]{Alderson2023}. A \licar{} fit of G395H alone has 12 sampled parameters with independent noise, 14 with the template, and 18 with the GP, and the flux level $\alpha_j$ of each of the 329 channels is set to its best-fit value (Eq.~(\ref{eq:alpha})) instead of being sampled.

At first, we fitted the G395H data alone with each noise treatment of Sect.~\ref{sec:method}. The results are given in Table~\ref{tab:application}, the posteriors of water in Fig.~\ref{fig:h2o}, and those of all atmospheric parameters in Fig.~\ref{fig:corner}. All \licar{} fits of the 1.20.2 files give the same atmosphere. Water is between $\log_{10}X_\mathrm{H_2O}=-4.16$ and $-4.06$, $T_\mathrm{irr}$ between 1057 and 1066\,K, and only 4--5\% of each posterior lies below $\log_{10}X_\mathrm{H_2O}=-5$. When we model the shared noise, it narrows the 68\% interval of water from 1.08 to 0.94--0.99\,dex.

When we model the shared noise, in any of the three ways, the evidence ($\ln Z$) increases. So the retrieved atmospheric parameters remain the same but the evidence is much higher than the independent noise. Relative to independent noise, $\ln Z$ rises by 2148 with the GP with equal loadings, by 2503 with the template, and by 2606 with the GP with learned loadings. We counted the shared patterns in the same way as in Sect.~\ref{sec:validation} and found one in the residuals of the fit with independent noise on each detector. The strongest pattern has a singular value of 33.3 for NRS1 and 65.1 for NRS2, well above the largest values that white noise alone would give (21.7 and 25.0), while the second strongest is below these limits (20.2 and 23.1). Spread over all channels and times, the strongest pattern amounts to about 0.3 (NRS1) and 0.5 (NRS2) times the uncertainty of each point. Therefore, the real G395H data look more like S1 and not S2. On NRS1, the shared series has $\sigma_\mathrm{gp}\approx110$\,ppm on a time-scale $\rho\approx20$\,min, plus $\sigma_\mathrm{w}\approx130$\,ppm from one time step to the next. On NRS2 these are 230\,ppm over about 2.6\,h and 490\,ppm. With the learned loadings, the noise scale factors $s_c$ fall from 0.99 and 1.18 to 0.94 and 1.04. Thus the shared noise is clearly present, but modelling it changes the atmosphere very little.

\begin{table*}
  \caption{Retrievals of WASP-39\,b from the G395H data alone.}
  \label{tab:application}
  \centering
  \renewcommand{\arraystretch}{1.3}
  \small
  \begin{tabular}{lccccccc}
    \hline\hline
    Fit & $\log_{10}X_\mathrm{H_2O}$ & $\log_{10}X_\mathrm{CO_2}$ & $\log_{10}X_\mathrm{SO_2}$ & $T_\mathrm{irr}$ (K) & $\log_{10}P_\mathrm{cloud}$ (Pa) & $f_\mathrm{low}$ (\%) & $\ln Z$ \\
    \hline\noalign{\smallskip}
    \licar{}, independent noise & $-4.06^{+0.48}_{-0.60}$ & $-5.72^{+0.59}_{-0.62}$ & $-6.33^{+0.42}_{-0.82}$ & $1057^{+100}_{-107}$ & $2.73^{+0.33}_{-0.28}$ & 5 & 192585.5 \\
    \licar{}, template & $-4.06^{+0.45}_{-0.49}$ & $-5.72^{+0.55}_{-0.52}$ & $-6.26^{+0.35}_{-0.50}$ & $1063^{+90}_{-100}$ & $2.71^{+0.32}_{-0.25}$ & 4 & 195088.0 \\
    \licar{}, GP, equal loadings & $-4.09^{+0.47}_{-0.52}$ & $-5.74^{+0.55}_{-0.55}$ & $-6.29^{+0.37}_{-0.47}$ & $1066^{+88}_{-101}$ & $2.73^{+0.31}_{-0.26}$ & 4 & 194733.5 \\
    \licar{}, GP, learned loadings & $-4.16^{+0.45}_{-0.49}$ & $-5.79^{+0.52}_{-0.51}$ & $-6.23^{+0.32}_{-0.41}$ & $1061^{+86}_{-99}$ & $2.78^{+0.28}_{-0.27}$ & 4 & 195191.8 \\
    \licar{}, template, pipeline 3.0.0 & $-3.59^{+0.39}_{-0.51}$ & $-5.18^{+0.49}_{-0.59}$ & $-6.09^{+0.31}_{-0.70}$ & $992^{+131}_{-76}$ & $2.50^{+0.23}_{-0.21}$ & 0 & -- \\
    \licar{}, template, step fitted & $-4.07^{+0.45}_{-0.51}$ & $-5.71^{+0.53}_{-0.55}$ & $-6.26^{+0.33}_{-0.50}$ & $1062^{+94}_{-98}$ & $2.71^{+0.29}_{-0.24}$ & 4 & -- \\
    \addlinespace
    Two-step & $-6.25^{+2.19}_{-0.25}$ & $-7.58^{+1.91}_{-0.20}$ & $-7.48^{+1.19}_{-0.19}$ & $1127^{+92}_{-100}$ & $4.44^{+1.05}_{-1.69}$ & 67 & -- \\
    Two-step, step fitted & $-4.83^{+0.80}_{-1.62}$ & $-6.38^{+0.86}_{-1.27}$ & $-6.79^{+0.68}_{-0.77}$ & $1070^{+90}_{-94}$ & $3.19^{+1.97}_{-0.51}$ & 46 & -- \\
    Two-step, pipeline 3.0.0 & $-3.49^{+0.42}_{-0.53}$ & $-5.01^{+0.57}_{-0.64}$ & $-5.87^{+0.26}_{-0.38}$ & $951^{+125}_{-77}$ & $2.53^{+0.27}_{-0.21}$ & 2 & -- \\
    \noalign{\smallskip}\hline
  \end{tabular}
  \tablefoot{Medians and 68\% intervals. $f_\mathrm{low}$ is the fraction of the posterior with $\log_{10}X_\mathrm{H_2O}<-5$. All fits have the depth offset between the two detectors and use the files of pipeline version 1.20.2 (unless stated otherwise) with the tilt step corrected before the fit (Sect.~\ref{sec:data}). ``Step fitted'' means the step is fitted in each channel instead. $\ln Z$ is given only for fits of the same data and the fits with the step fitted or with pipeline version 3.0.0 have different data.}
\end{table*}

\begin{figure*}
  \centering
  \includegraphics[width=0.65\textwidth]{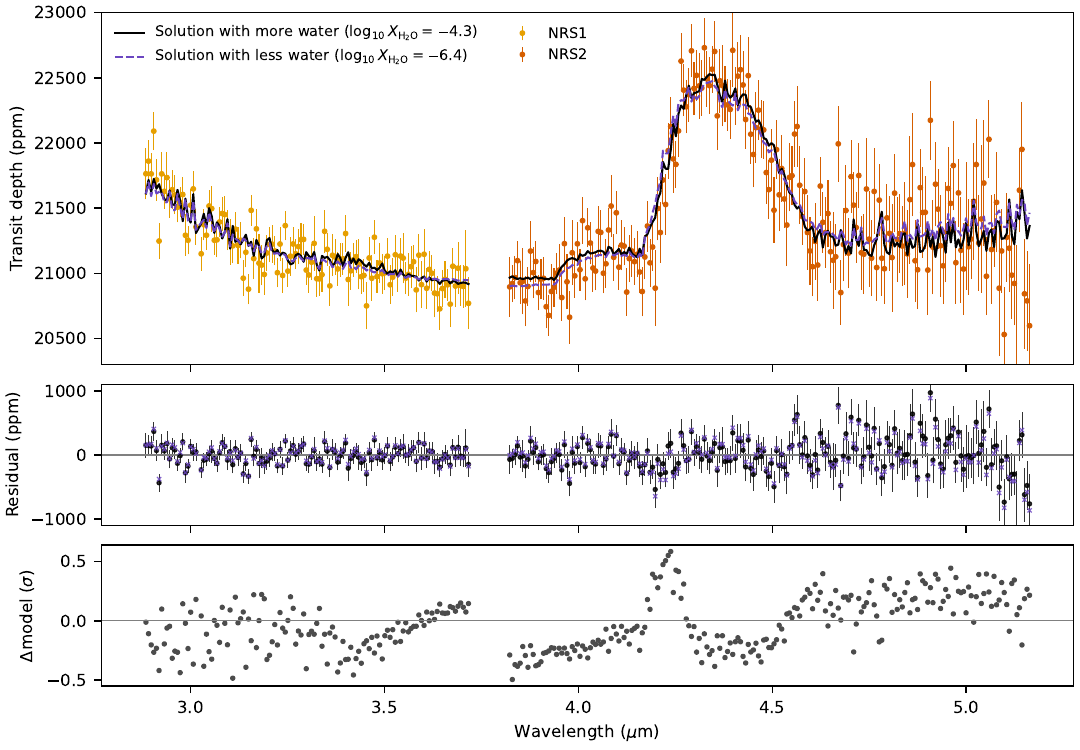}
  \caption{G395H spectrum extracted in the first step of the traditional two-step analysis, with the best-fitting model of each of the two water solutions of its second step (highest likelihood within each solution, each with its own depth offset of NRS1). Middle: residuals of both models (dots: more water; crosses: less water). Bottom: difference between the two models (less minus more water) in units of the depth uncertainties.}
  \label{fig:solutions}
\end{figure*}

The traditional two-step analysis of the same G395H lightcurves provides $\log_{10}X_\mathrm{H_2O}=-6.25^{+2.19}_{-0.25}$ with 67\% of the posterior below $-5$. Its posterior has two peaks (Fig.~\ref{fig:h2o}). The main one is a second solution with less water ($\log_{10}X_\mathrm{H_2O}\approx-6.4$) and a cloud deck at higher pressure (Table~\ref{tab:application}). Compared with the other peak which matches the \licar{} result, H$_2$O and CO$_2$ are 100--200 times less abundant and SO$_2$ about 20 times less, and the cloud top is near 1\,bar instead of near 6\,mbar, so the atmosphere is almost cloud-free. Such an atmosphere differs from the analyses of WASP-39\,b that combine several instruments, which need clouds to explain the muted features \citep{Carter2024}, and from the 3--10 times solar metallicity found with atmospheric grids from the same G395H observation \citep{Alderson2023}. Free-chemistry retrievals of the G395H spectrum alone, however, also find little water \citep[][discussed below]{Lueber2024}. It is also removed when the G140H data are added (shown below). To see why the two analyses have different solutions from the same lightcurves, we compared the best-fitting model of each solution. Both fit the extracted spectrum equally well ($\chi^2=299.3$ with less water and 299.8 with more water, for 326 channels). The depth offset of NRS1 compensates for the difference between the two atmospheres ($+54$ and $-53$\,ppm), and the two models differ by less than $0.6\sigma$ in every channel (Fig.~\ref{fig:solutions}). The extracted spectrum therefore cannot tell the two solutions apart, and which of them dominates the posterior depends on details of the first step, such as the treatment of the tilt step and the pipeline version (Table~\ref{tab:application}). The lightcurves can tell them apart. With the atmosphere fixed at each solution and the other parameters refitted, the solution with more water fits the lightcurves better by $2\Delta\ln\mathcal{L}=5$--9, depending on the noise model. So the two-step result is decided by choices made in the first step, while the \licar{} result is the same for all three noise models. The two-step result also depends on how the tilt step is treated and on the version of the pipeline (Appendix~\ref{app:tilt}).

We found that adding the G140H and PRISM helps in removing the low-water solution. The two-step analysis of all three data sets gives $\log_{10}X_\mathrm{H_2O}=-2.96^{+0.18}_{-0.20}$, $\log_{10}X_\mathrm{CO_2}=-4.26^{+0.26}_{-0.27}$, $\log_{10}X_\mathrm{SO_2}=-5.76^{+0.17}_{-0.20}$, and $T_\mathrm{irr}=837^{+32}_{-39}$\,K, with no posterior below $\log_{10}X_\mathrm{H_2O}=-5$. These fits use the G395H files of version 1.20.2 with the tilt step corrected before the fit. The depth offsets relative to G395H are $+87^{+16}_{-17}$\,ppm for G140H and $+36\pm18$\,ppm for PRISM. Offsets between the transmission spectra of different modes are also seen in the published reductions \citep{Carter2024}. In this two-step fit, G395H is treated as one data set, without a depth offset between its two detectors. The \licar{} fit of all three data sets has this offset ($-87^{+24}_{-25}$\,ppm for NRS1) and gives $\log_{10}X_\mathrm{H_2O}=-3.16^{+0.19}_{-0.20}$, $\log_{10}X_\mathrm{CO_2}=-4.80^{+0.25}_{-0.26}$, $\log_{10}X_\mathrm{SO_2}=-5.93^{+0.19}_{-0.23}$, and $T_\mathrm{irr}=922^{+34}_{-33}$\,K, also with no posterior below $\log_{10}X_\mathrm{H_2O}=-5$ (Figs.~\ref{fig:corner} and \ref{fig:spectrum}; all parameters in Appendix~\ref{app:posteriors}). The two analyses agree in water within their uncertainties, while $T_\mathrm{irr}$ differs by 85\,K and CO$_2$ by 0.5\,dex. The water bands of G140H at 1.15 and 1.4\,$\mu$m fix the water abundance directly, so the degeneracy between water, the temperature, and the cloud deck that allows two solutions in G395H no longer exists. With G395H alone, \licar{} gives less water and a higher temperature than the fit of all three data sets. In G395H, the size of the absorption features depends on both the water abundance and the temperature, so a cooler atmosphere with more water is also consistent with these data. In the \licar{} fit with the template, the posterior samples with $\log_{10}X_\mathrm{H_2O}$ between $-4.5$ and $-4$ have a median $T_\mathrm{irr}$ of 1090\,K, and those between $-3.5$ and $-3$ have 950\,K (correlation coefficient $-0.59$).

\begin{figure*}
  \centering
  \includegraphics[width=0.65\textwidth]{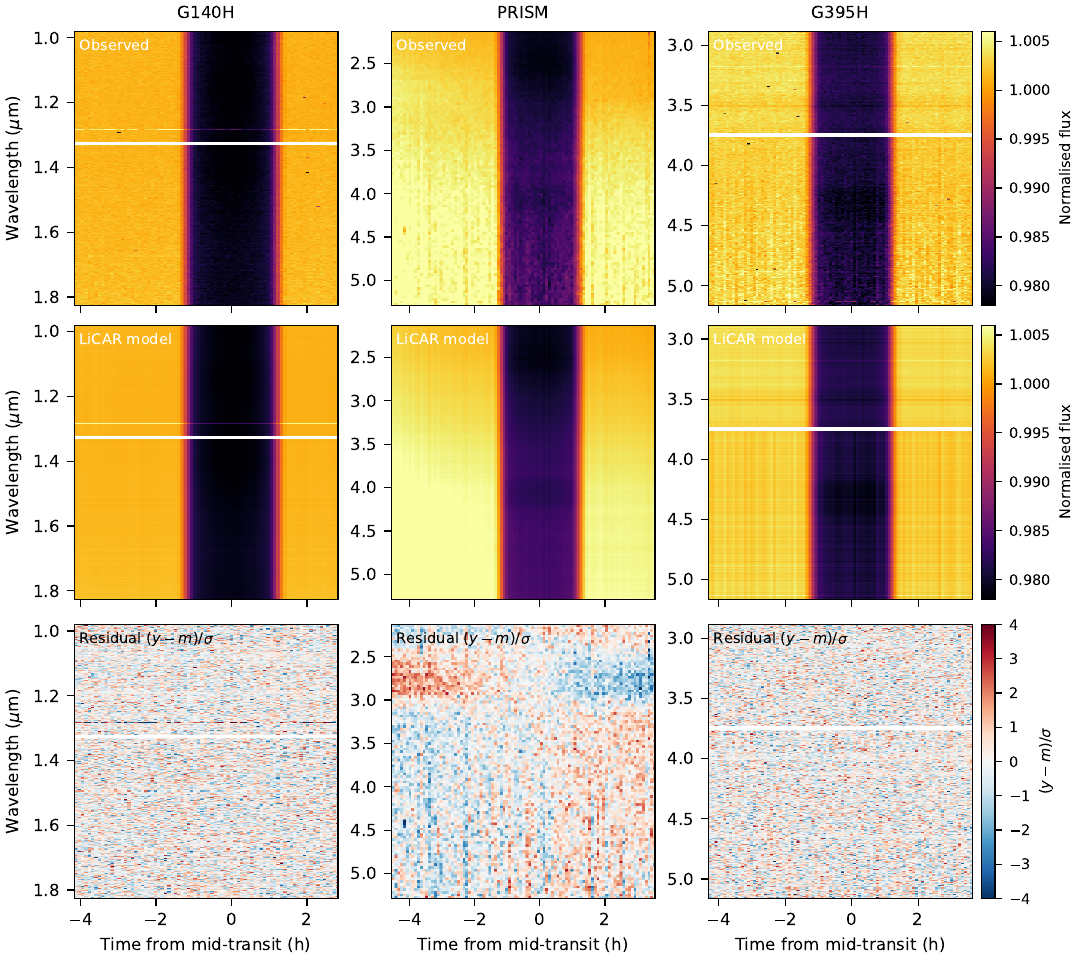}
  \caption{Lightcurves of the \licar{} fit of all three data sets, with the template. Columns: G140H, PRISM, and G395H. Top: the observed flux of each channel, normalised by its median. Middle: the \licar{} model at the maximum-likelihood point, including the flux levels, the ramp, and the template. Bottom: the residuals divided by the scaled uncertainties. White rows mark the gaps between the two detectors.}
  \label{fig:cube}
\end{figure*}

\citet{Alderson2023} found that about $10^{-6}$ of SO$_2$ (volume mixing ratio) is needed to fit the feature at 4.1\,$\mu$m in the G395H spectrum. We find $10^{-6.2}$ from G395H with \licar{} and $10^{-5.8}$ from all three data sets with the two-step analysis. Free-chemistry retrievals of the G395H spectrum give less water than our \licar{} fit. \citet{Lueber2024} find $\log_{10}X_\mathrm{H_2O}=-5.28^{+0.37}_{-0.36}$ with an optically thin grey cloud and $-6.35^{+0.34}_{-0.33}$ with a non-grey cloud. Their conclusion is that water from G395H alone depends on the cloud model. These values are near the low-water solution of our two-step analysis. From the PRISM spectrum they find $-3.10^{+0.20}_{-0.19}$ with a grey cloud and $-3.53^{+0.44}_{-0.31}$ with a non-grey cloud, close to our fits of all three data sets. From the same G395H transit, \citet{Savel2026} find $\log_{10}X_\mathrm{H_2O}=-2.5\pm0.3$ with a cross-correlation retrieval. But water from free-chemistry retrievals also depends on how the same observation was reduced. \citet{Constantinou2023} find $-4.85$ and $-3.29$ from two reductions of the PRISM data between 3 and 5\,$\mu$m, and \citet{RoyPerez2026} find differences of more than an order of magnitude between six reductions of the PRISM spectrum. Since our fits use free chemistry, they do not give a metallicity directly.

\section{Discussion and future work}
\label{sec:discussions}

The G395H lightcurves show that shared noise survives the standard pipeline. We find one dominant shared pattern on each detector in the \texttt{x1dints} files of WASP-39\,b for both pipeline versions, 1.20.2 and 3.0.0 (Sect.~\ref{sec:application}). In version 3.0.0 it is about one third weaker in NRS1 and half as strong in NRS2, but the step that lowers it also removes part of the transit, by up to 1.5\% of its depth in NRS2. This change of the depths was enough to move most of the two-step posterior from one water solution to the other. Cleaning the shared noise before the fit is therefore not cost-free. When it is fitted together with the transit, as in \licar{}, the trade-off between the two enters the uncertainties instead of changing the data.

Within the two-step analysis, the common-mode correction does not correct the error bars in our simulations (Sect.~\ref{sec:validation}). The covariance of the depths can be estimated from the residuals of the lightcurves \citep{Holmberg2023} or from a joint fit of all lightcurves with a 2D GP \citep{Fortune2024}. The latter is the most complete treatment within the two-step analysis, but the correlated noise has to be separable in wavelength and time, and the atmosphere is fitted afterwards to the depths and their covariance. \citet{Fortune2024} also showed with 500 simulated noise realisations of optical lightcurves that fitting the channels separately, with or without a common-mode correction, gives uncertainties that are too small or too large for some parameters of a simple model of the spectrum. Our simulations show that the same happens for JWST lightcurves and a retrieval of chemical abundances. A GP can also be added to the retrieval of the spectrum \citep{Rotman2025}. But in our simulations the atmospheric model and the depth offset reproduce 95\% or more of the error that the shared noise adds to the depths (Sect.~\ref{sec:validation}), so the spectrum alone reveals very little of this noise.

\licar{} measures the shared noise in the lightcurves, where it can be seen both in time and across channels, and the residual cube of a fit shows how many shared patterns there are. The amplitudes and time-scales of the shared series are sampled together with the atmosphere, the depth offsets, and the transit times, so their uncertainties reach the atmospheric posterior directly and no summary statistic of the depths \citep{Changeat2024} is needed. The loadings are estimated beforehand from the residuals and held fixed. The two-step analysis reaches the same constraints when the covariance of the depths is known. We needed 150 extra simulated data sets to estimate it, and even these were not enough in one case (Sect.~\ref{sec:validation}). A real observation provides only one.

Also, a higher evidence does not necessarily mean correct error bars. On the G395H data, the template and both GP models raise $\ln Z$ by more than 2000 relative to independent noise (Table~\ref{tab:application}). However in the simulations, the template and the GP with equal loadings give error bars that are even smaller than with independent noise and it is only the GP with learned loadings that comes close to the correct ones (Table~\ref{tab:validation}). Therefore, we recommend the GP with learned loadings with the number of shared series taken from the residuals as the noise model for \licar{}.

In this work, the fit of all three data sets used the template, and we did not repeat it with the GP with learned loadings. Its residuals contain two shared patterns in the PRISM data, which is the case where the template gives too small error bars in our simulations (Fig.~\ref{fig:cube}). Its uncertainties are therefore conditional on the template. In a fit of the PRISM data alone, the GP with learned loadings removes these patterns and gives the same water as the template, $\log_{10}X_\mathrm{H_2O}=-2.81^{+0.35}_{-0.39}$ against $-2.75^{+0.34}_{-0.36}$, with intervals of similar width (Appendix~\ref{app:prism}).

Our \licar{} analysis in this work also has a few limitations. The orbit, apart from the time of mid-transit, and the limb-darkening coefficients were fixed in both analyses, so their uncertainties are not propagated. The simulations of Sect.~\ref{sec:validation} had to be linearised, so they describe a single Gaussian solution and cannot show how often noise moves a retrieval from one water solution to the other. In them, the hyperparameters of the GP were fixed for each simulated data set. The loadings of the shared series were learned from the residuals of the fit with independent noise and then kept fixed, and the template was treated as free of noise. The atmospheric model contains only H$_2$O, CO$_2$, SO$_2$, and a grey cloud. It has no CO, although CO was detected in the same G395H observation \citep{Grant2023}, so the retrieved abundances may change when CO is included. The three data sets were processed with different versions of the pipeline (Sect.~\ref{sec:data}), and the water abundance from the G395H files changes by about 0.5\,dex between versions 1.20.2 and 3.0.0 also in \licar{} (Sect.~\ref{sec:application}). Each likelihood evaluation computes a \taurex{} spectrum and about 66\,000 model fluxes, and the retrievals needed 1.35 million evaluations for G395H alone and 6.56 million for all three data sets. Keeping the time axis also makes it possible to model stellar activity in the likelihood (Appendix~\ref{app:activity}).

\section{Conclusions}
\label{sec:conclusions}

Following are our conclusions.
\begin{enumerate}

    \item \licar{} fits a free-chemistry \taurex{} atmosphere directly to the spectroscopic lightcurves of several JWST NIRSpec data sets at once. No transmission spectrum is extracted first. The atmospheric, instrumental, noise, and orbital (in principle) parameters can be sampled together, so their uncertainties seep into the atmospheric posterior directly.

    \item A traditional two-step analysis is sufficient when the noise is Gaussian and the covariance of the depths is known, because compressing the lightcurves into depths then loses little or no information about the atmosphere. For a real observation, this covariance has to be estimated from the lightcurves.

    \item When noise that is shared between channels is treated as independent, the uncertainties of the retrieved parameters are underestimated. This underestimation happens more severely in the traditional two-step analysis than in \licar{}. In our simulations of the G395H data with strong noise and a single shared component, the scatter of the retrieved $\log_{10}X_\mathrm{H_2O}$ exceeds the quoted uncertainties by a factor of 2.2 in the two-step analysis and 1.3 in \licar{}. At the noise level of the real data, the median $\chi^2_\nu$ of the fit to the spectrum remains close to unity, so the goodness of fit is not a good indicator of this underestimate.

    \item In our simulations of the G395H data, the shared noise has a different amplitude in each channel. Unlike the template and the GP with equal loadings that force the same amplitude on all channels, the GP with learned loadings gives much improved uncertainties. Its errors in the retrieved $\log_{10}X_\mathrm{H_2O}$ are typically 1.1--1.4 times the quoted uncertainties, whereas they are up to four times larger with the other two models. The amplitude of the shared noise also differs between channels in the real data, and in the PRISM data it even changes sign with wavelength, as reported for other systematics in NIRSpec data \citep{Alderson2023,Gordon2026}.

    \item From the G395H data of WASP-39\,b alone, \licar{} gives $\log_{10}X_\mathrm{H_2O}\approx-4.1$ for every noise model, whether or not the tilt step is fitted, and $\approx-3.6$ for every noise model from the files of pipeline version 3.0.0. The traditional two-step analysis also finds a second solution, with about 100 times less water and almost no clouds. Both solutions fit the extracted spectrum equally well, so small changes in the data reduction or in the lightcurve fits of the first step move the posterior between them. The share of the posterior in the low-water solution is 67\% in our reference analysis, 46\% when the tilt step is fitted and 2\% with pipeline version 3.0.0. On the other hand, lightcurves prefer the solution with more water ($2\Delta\ln\mathcal{L}=5$--9) and \licar{} (which fits the lightcurves) finds only this solution.

    \item The advantage of fitting the lightcurves is largest when the traditional two-step fit on spectrum allows for more than one atmospheric configurations. When the G140H and PRISM data are added to the G395H data, the low-water solution disappears and \licar{} and the traditional two-step analysis agree on the water abundance within their uncertainties.

\end{enumerate}

\section*{Data availability}

The JWST observations used in this work are publicly available from MAST (\url{https://mast.stsci.edu}) under programmes 1366 and 8017.
MAST now provides these observations processed with version 3.0.0 of the pipeline. The \texttt{x1dints} files used in this work, including those of versions 1.20.2 (G395H) and 2.0.1 (PRISM), the fitted lightcurves, the spectra of the two-step analysis, and the posterior samples of all retrievals are available on Zenodo at \url{https://doi.org/10.5281/zenodo.25384309}. The \licar{} code and the scripts that reproduce the figures and tables of this paper are available at \url{https://github.com/prashant050701/timeDomainRetrieval}.

\begin{acknowledgements}
This research was funded by the National Science Centre, Poland, grant no. 2026/61/N/ST9/04249.
This work is based on observations made with the NASA/ESA/CSA James Webb Space Telescope. The data were obtained from the Mikulski Archive for Space Telescopes at the Space Telescope Science Institute, which is operated by the Association of Universities for Research in Astronomy, Inc., under NASA contract NAS 5-03127 for JWST. These observations are associated with programmes 1366 and 8017. This research made use of \taurex{} \citep{AlRefaie2021}, \texttt{batman} \citep{Kreidberg2015}, \texttt{MultiNest} \citep{Feroz2009} through \texttt{PyMultiNest} \citep{Buchner2014}, \texttt{celerite2} \citep{ForemanMackey2017}, \texttt{ExoTiC-LD} \citep{Grant2024}, and the JWST calibration pipeline \citep{Bushouse2023}.
\end{acknowledgements}

\bibliographystyle{aa}
\bibliography{refs}

\begin{appendix}
\nolinenumbers

\section{Priors}
\label{app:priors}

All priors are uniform (Table~\ref{tab:priors}). The atmospheric priors are the same in every fit and in both analyses. The remaining parameters of the temperature profile of \citet{Guillot2010} are fixed at the default values of \taurex{}, which are $\kappa_\mathrm{irr}=0.01$, $\kappa_\mathrm{v1}=\kappa_\mathrm{v2}=0.005$, $\alpha=0.5$, and $T_\mathrm{int}=100$\,K.

\begin{table}
  \caption{Priors of the sampled parameters.}
  \label{tab:priors}
  \centering
  \small
  \setlength{\tabcolsep}{3pt}
  \begin{tabular}{lll}
    \hline\hline
    Parameter & G395H alone & All three data sets \\
    \hline\noalign{\smallskip}
    \multicolumn{3}{l}{\textit{Atmosphere (both analyses)}} \\
    $R_\mathrm{p}$ at 10\,bar ($R_\mathrm{J}$) & $\mathcal{U}(1.0,1.5)$ & $\mathcal{U}(1.0,1.5)$ \\
    $T_\mathrm{irr}$ (K) & $\mathcal{U}(700,1600)$ & $\mathcal{U}(700,1600)$ \\
    $\log_{10}X_\mathrm{H_2O}$ & $\mathcal{U}(-12,-1)$ & $\mathcal{U}(-12,-1)$ \\
    $\log_{10}X_\mathrm{CO_2}$ & $\mathcal{U}(-8,-1)$ & $\mathcal{U}(-8,-1)$ \\
    $\log_{10}X_\mathrm{SO_2}$ & $\mathcal{U}(-12,-1)$ & $\mathcal{U}(-12,-1)$ \\
    $\log_{10}P_\mathrm{cloud}$ (Pa) & $\mathcal{U}(-1,6)$ & $\mathcal{U}(-1,6)$ \\
    \addlinespace
    \multicolumn{3}{l}{\textit{\licar{}}} \\
    $\Delta t_v$ (s) & $\mathcal{U}(-1200,1200)$ & $\mathcal{U}(-30,30)$$^{a}$ \\
    $\Delta_c$, G395H NRS1 (ppm) & $\mathcal{U}(-3000,3000)$ & $\mathcal{U}(-400,400)$ \\
    $\Delta_c$, G140H and PRISM (ppm) & -- & $\mathcal{U}(-400,400)$ \\
    $A_c$, G395H NRS1 (ppm) & $\mathcal{U}(-5000,5000)$ & $\mathcal{U}(-500,500)$ \\
    $\tau_c$, G395H NRS1 (s) & $\mathcal{U}(60,40\,000)$ & $\mathcal{U}(60,40\,000)$ \\
    $\gamma_c$ & $\mathcal{U}(-5,5)$ & $\mathcal{U}(0.5,1.5)$ \\
    $\log_{10}s_c$ & $\mathcal{U}(-0.5,0.8)$ & $\mathcal{U}(c-0.1,c+0.1)$$^{b}$ \\
    $\log_{10}\sigma_\mathrm{gp}$ (ppm) & $\mathcal{U}(1,4.5)$ & -- \\
    $\log_{10}\rho$ (d) & $\mathcal{U}(-2.5,0.7)$ & -- \\
    $\log_{10}\sigma_\mathrm{w}$ (ppm) & $\mathcal{U}(0,4)$ & -- \\
    \addlinespace
    \multicolumn{3}{l}{\textit{Two-step analysis, second step}} \\
    $\Delta_c$, G395H NRS1 (ppm) & $\mathcal{U}(-3000,3000)$ & -- \\
    $\Delta_c$, G140H and PRISM (ppm) & -- & $\mathcal{U}(-1000,1000)$ \\
    $\log_{10}s_v$, per visit & -- & $\mathcal{U}(-0.3,0.5)$ \\
    \noalign{\smallskip}\hline
  \end{tabular}
  \tablefoot{$\Delta t_v$ is relative to the reference mid-transit time of each visit. Only G395H NRS1 has a fitted ramp ($A_c$, $\tau_c$); in the fits with the template, the template carries the ramps of the other data sets. The GP priors apply to each shared series. In the two-step analysis, the mid-transit time is fixed and the first step has no priors.
  \tablefoottext{a}{$\mathcal{U}(-360,-300)$ for G140H, whose transit is about 330\,s earlier than predicted by the ephemeris. With the period of \citet{Carter2024}, 4.0552842\,d, the prediction moves about 230\,s earlier.}
  \tablefoottext{b}{$c=-0.02$ and $0.03$ for G395H NRS1 and NRS2, $-0.05$ and $-0.02$ for G140H NRS1 and NRS2, and $0.17$ for PRISM, from preliminary fits.}}
\end{table}

\section{Posteriors of the fit of all three data sets}
\label{app:posteriors}

Table~\ref{tab:posteriors} gives the posteriors of all sampled parameters of the \licar{} fit of all three data sets, with the template, and of the second step of the traditional two-step analysis. The time-scale $\tau_c$ of the G395H NRS1 ramp is not constrained, because the amplitude $A_c$ of this ramp is consistent with zero.

\begin{table}
  \caption{Posteriors of the fits of all three data sets.}
  \label{tab:posteriors}
  \centering
  \renewcommand{\arraystretch}{1.3}
  \small
  \setlength{\tabcolsep}{3pt}
  \resizebox{\columnwidth}{!}{%
  \begin{tabular}{lcc}
    \hline\hline
    Parameter & \licar{}, template & Two-step \\
    \hline\noalign{\smallskip}
    $R_\mathrm{p}$ at 10\,bar ($R_\mathrm{J}$) & $1.2160^{+0.0046}_{-0.0049}$ & $1.2240^{+0.0055}_{-0.0053}$ \\
    $T_\mathrm{irr}$ (K) & $922^{+34}_{-33}$ & $837^{+32}_{-39}$ \\
    $\log_{10}X_\mathrm{H_2O}$ & $-3.16^{+0.19}_{-0.20}$ & $-2.96^{+0.18}_{-0.20}$ \\
    $\log_{10}X_\mathrm{CO_2}$ & $-4.80^{+0.25}_{-0.26}$ & $-4.26^{+0.26}_{-0.27}$ \\
    $\log_{10}X_\mathrm{SO_2}$ & $-5.93^{+0.19}_{-0.23}$ & $-5.76^{+0.17}_{-0.20}$ \\
    $\log_{10}P_\mathrm{cloud}$ (Pa) & $2.53^{+0.16}_{-0.15}$ & $2.56^{+0.16}_{-0.14}$ \\
    \addlinespace
    $\Delta t_v$, G395H (s) & $0.3^{+1.0}_{-1.1}$ & -- \\
    $\Delta t_v$, G140H (s) & $-332.1^{+0.5}_{-0.5}$ & -- \\
    $\Delta t_v$, PRISM (s) & $3.3^{+1.1}_{-1.0}$ & -- \\
    $\Delta_c$, G395H NRS1 (ppm) & $-87^{+24}_{-25}$ & -- \\
    $\Delta_c$, G140H (ppm) & $55^{+23}_{-23}$ & $87^{+16}_{-17}$ \\
    $\Delta_c$, PRISM (ppm) & $-35^{+22}_{-22}$ & $36^{+18}_{-17}$ \\
    $A_c$, G395H NRS1 (ppm) & $14^{+31}_{-29}$ & -- \\
    $\tau_c$, G395H NRS1 (s) & $23\,000^{+12\,000}_{-16\,000}$ & -- \\
    $\gamma_c$, G395H NRS1 / NRS2 & $0.988^{+0.031}_{-0.031}$ / $0.992^{+0.015}_{-0.015}$ & -- \\
    $\gamma_c$, G140H NRS1 / NRS2 & $0.988^{+0.023}_{-0.024}$ / $0.999^{+0.034}_{-0.036}$ & -- \\
    $\gamma_c$, PRISM & $1.011^{+0.008}_{-0.009}$ & -- \\
    $\log_{10}s_c$, G395H NRS1 / NRS2 & $-0.021^{+0.003}_{-0.003}$ / $0.027^{+0.002}_{-0.002}$ & $-0.006^{+0.017}_{-0.017}$ \\
    $\log_{10}s_c$, G140H NRS1 / NRS2 & $-0.052^{+0.003}_{-0.003}$ / $-0.025^{+0.002}_{-0.003}$ & $0.039^{+0.018}_{-0.016}$ \\
    $\log_{10}s_c$, PRISM & $0.171^{+0.003}_{-0.003}$ & $0.145^{+0.032}_{-0.031}$ \\
    \noalign{\smallskip}\hline
  \end{tabular}}
  \tablefoot{Medians and 68\% intervals. The \licar{} depth offsets are relative to G395H NRS2, those of the two-step analysis relative to G395H. The two-step analysis has one error scale per visit (G395H, G140H, PRISM) and no offset between the G395H detectors.}
\end{table}

\section{Fits of the PRISM data alone}
\label{app:prism}

\begin{figure}
  \centering
  \includegraphics[width=\columnwidth]{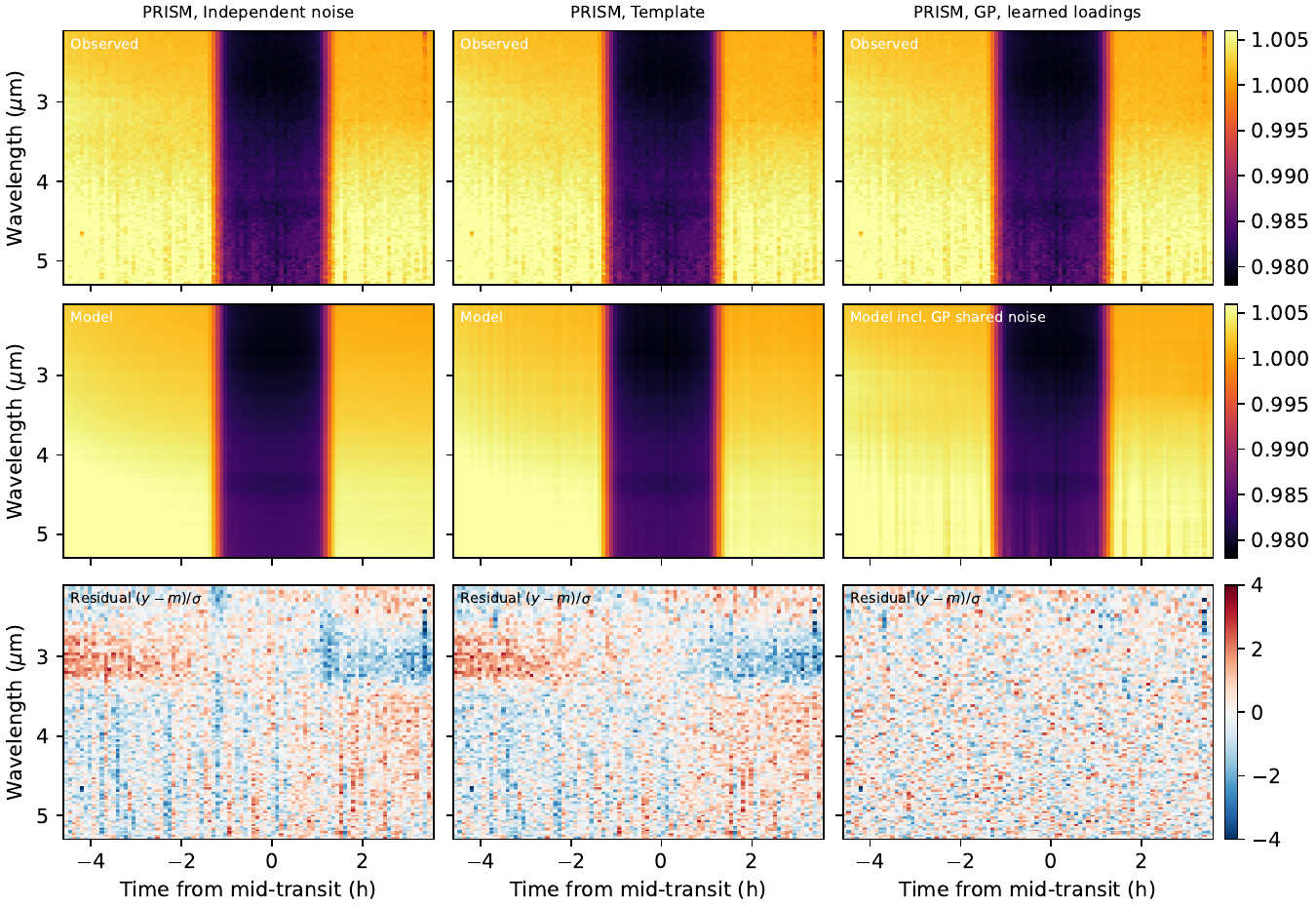}
  \caption{Lightcurves of the PRISM data alone, fitted with \licar{}. Columns: independent noise, the template, and the GP with learned loadings, whose model includes the fitted shared series. Top: observed flux; middle: model at the maximum-likelihood point; bottom: residuals divided by the scaled uncertainties.}
  \label{fig:prism}
\end{figure}

The residuals of the \licar{} fit of all three data sets contain shared patterns in the PRISM data (Sect.~\ref{sec:discussions}). To test whether they affect the atmosphere, we fitted the PRISM data alone, between 2.1 and 5.3\,$\mu$m, with three noise treatments (independent noise, the GP with learned loadings, and the template). Without the template, a linear trend in time is added to the ramp of Eq.~(\ref{eq:ramp}). The loadings were learned from the residuals of the fit with independent noise, which contain three shared patterns, with singular values of 51.7, 36.4, and 22.2 against a white-noise limit of 20.6. With independent noise, the fit gives $\log_{10}X_\mathrm{H_2O}=-2.76^{+0.36}_{-0.44}$ and $T_\mathrm{irr}=945^{+79}_{-63}$\,K. The GP with learned loadings gives $-2.81^{+0.35}_{-0.39}$ and $1019^{+112}_{-90}$\,K and raises $\ln Z$ by 2517. The template gives $-2.75^{+0.34}_{-0.36}$ and $940^{+60}_{-55}$\,K and raises $\ln Z$ by 527. None of the three posteriors extends below $\log_{10}X_\mathrm{H_2O}=-5$. The template leaves two shared patterns in the residuals, with singular values of 53.3 and 30.3. With the GP, the residuals that remain after the shared series are removed are close to white noise (Fig.~\ref{fig:prism}).

\section{The traditional two-step analysis}
\label{app:twostep}

For the traditional retrieval, in the first step, each channel is fitted separately with the same transit model, fixed orbit and limb darkening, multiplied by $a_j + b_j t + c_j r_c(t)$ i.e. a normalisation, a linear trend, and its own amplitude of the same common-mode template. The mid-transit time is fixed at the white-light value. For the uncertainty of each depth we took the larger of two estimates. The first is the formal error, scaled by $\sqrt{\chi^2_\nu}$. And the second is from a moving-block bootstrap where we refitted the depth, in a linearised fit, to residuals resampled in blocks of six consecutive time steps, which keeps the correlation in time on scales shorter than a block that the formal error ignores. In the second step, the resulting spectrum is fitted with the same \taurex{} model and atmospheric priors and with depth offsets between the data sets (in the fit of all three data sets, without the offset between the two G395H detectors; Sect.~\ref{sec:application}), assuming independent depth uncertainties; when several visits were fitted together, we also sampled one error scale per visit. Thus the two analyses share the lightcurves, the channels, the transit geometry, and the atmospheric model. They differ in four ways (which matter for Sect.~\ref{sec:application}). The two-step analysis has a linear trend and a common-mode coefficient for every channel, where \licar{} has one common-mode amplitude per data set; it fixes the timing, where \licar{} samples it; it estimates the depth uncertainties channel by channel; and it ignores any covariance between channels.

\section{Shared noise injected into the real lightcurves}
\label{app:injection}

\begin{figure*}
  \centering
  \includegraphics[width=0.7\textwidth]{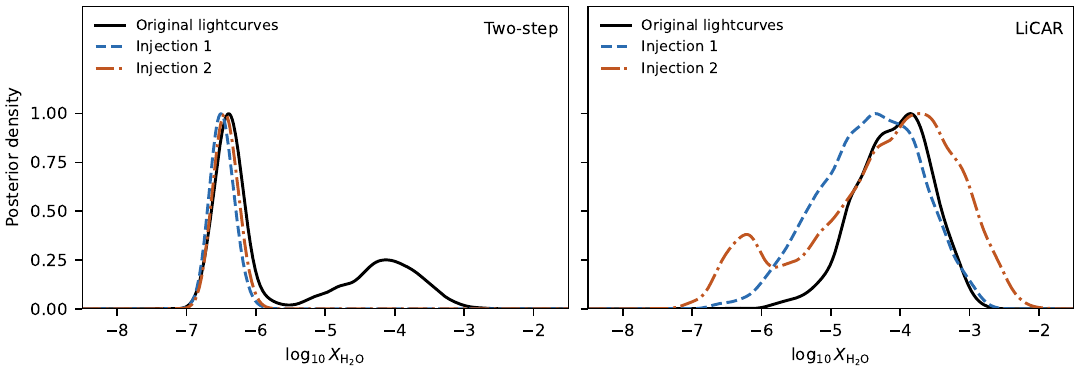}
  \caption{Posterior of the water abundance from the G395H lightcurves before and after injecting shared noise of type S1 at the strong level in only two realisations. Left: the traditional two-step analysis. Right: \licar{} with independent noise. Both include the depth offset between the two detectors.}
  \label{fig:injection}
\end{figure*}

We ran \licar{} with independent noise and the two-step analysis, both with the depth offset. Here the truth is not known, so we compared with the fits to the original lightcurves. \licar{} gives $\log_{10}X_\mathrm{H_2O}=-4.40^{+0.68}_{-0.82}$ and $-4.06^{+0.85}_{-1.36}$, against $-4.06^{+0.48}_{-0.60}$ without the injection. Both are within $1\sigma$, with 68\% intervals that are 1.4 and 2.0 times wider. The noise scale factors $s_c$ rise from 0.99 and 1.18 to 2.2--2.4, and the fitted depth offsets are $+1111\pm72$ and $-460\pm70$\,ppm. The two-step analysis gives $-6.50^{+0.14}_{-0.11}$ and $-6.44^{+0.15}_{-0.13}$, against $-6.23^{+2.20}_{-0.28}$ without the injection, with 400 live points as for the injections (the difference between the two analyses for the original lightcurves is discussed in Sect.~\ref{sec:application}). Adding noise should not, on average, improve a measurement, yet the 68\% interval of the two-step analysis shrank from 2.5 to about 0.27\,dex, while that of \licar{} widened. With two realisations this alone does not show that the two-step error bars are too small, since the added noise can also shift the weight between the two water solutions, but both behaviours agree with the simulations (Fig.~\ref{fig:injection}).

\section{Tilt step and pipeline version}
\label{app:tilt}

When the tilt step was fitted in each channel together with the depth, instead of correcting it before the fit (Sect.~\ref{sec:data}), the two-step analysis gives $\log_{10}X_\mathrm{H_2O}=-4.83^{+0.80}_{-1.62}$ and the low-water solution accounts for 46\% of the posterior. \licar{} with the template gives $-4.07^{+0.45}_{-0.51}$, the same as with the corrected lightcurves. Of the processing steps recorded in the files, versions 1.20.2 and 3.0.0 of the pipeline differ only in the removal of the $1/f$ noise of the detectors (\texttt{clean\_flicker\_noise}), which was skipped in 1.20.2. The reference files are the same. In the 3.0.0 files the noise shared between the channels is about 30\% lower in NRS1 and half as large in NRS2, but this step also removes part of the transit. The flux outside the transit is the same in both versions, while the transit is up to 0.3\% shallower in NRS1 and 0.1--1.5\% shallower in NRS2, most at the longest wavelengths. The two-step analysis of the 3.0.0 files gives $-3.49^{+0.42}_{-0.53}$, with 2\% below $-5$. We multiplied the 1.20.2 depths by the fraction of the transit that remains in the 3.0.0 files, smoothed in wavelength, and repeated the two-step retrieval. It gives $-4.20^{+0.48}_{-0.63}$, with 12\% below $-5$. A smooth change of the depths of up to about 250\,ppm is therefore enough to move most of the two-step posterior from one solution to the other. From the 3.0.0 files, \licar{} gives $\log_{10}X_\mathrm{H_2O}=-3.59^{+0.39}_{-0.51}$ with the template, and the same within 0.01\,dex with independent noise and with the GP with learned loadings. It moves by about $1\sigma$ but stays in the high-water solution, which it finds already from the 1.20.2 files and which both analyses find from all three data sets. Our G140H files are from version 3.0.0, so their transit may be shallower in the same way; we did not measure this.

\section{Stellar activity}
\label{app:activity}

Active regions on the stellar surface can affect a transit in two ways. Unocculted spots and faculae change the light source of the transit and imprint false features on the spectrum \citep{Rackham2018}. They are usually treated in the retrieval, with a contamination factor applied to the model spectrum \citep{Pinhas2018}. But no best practice has yet emerged for this treatment \citep{Rackham2023}. This factor is computed from model spectra of the stellar surface and of the active regions, so any error in these models passes into the planetary spectrum. For the cool star TRAPPIST-1, the resulting uncertainty is about ten times larger than the precision of the observed spectrum \citep{Lim2023}. The contamination can also be degenerate with clouds and hazes \citep{Canas2026}. On the other hand, occulted active regions appear as localised features in the lightcurves and there is little consensus on how to treat them \citep{Murray2026}. They are often masked, which leaves the contamination in the depths or fitted with a spot-transit model such as \texttt{spotrod} \citep{Beky2014} or \texttt{starry} \citep{Luger2019}. Fitting usually recovers the depth better than masking, but it can also overcorrect for small or low-contrast spots and it inflates the depth uncertainties \citep{Murray2026}. Usually the position and size of a spot are derived from the white lightcurve before the channels are fitted \citep{FournierTondreau2025}. These properties are degenerate with each other. A small spot near the transit chord can produce the same bump in the lightcurve as a larger spot farther from it, and a small cool spot can resemble a larger warm one \citep{Murray2026}. Fitting all channels together with a shared spot geometry reduces the need to fix these properties in advance \citep{FournierTondreau2025} but the atmosphere is still retrieved afterwards from the spectrum. In the JWST analyses of HAT-P-18\,b and WASP-52\,b, the occulted regions were fitted in the lightcurves and the unocculted ones later in the retrieval from the spectrum and their properties were compared afterwards \citep{FournierTondreau2024,FournierTondreau2025}. Joint inference of the active regions and the planet has been identified as the way forward \citep{Rackham2023}.

\licar{} as a framework, has potential for this joint inference. Since the lightcurve of every channel is computed for each trial, the transit model can be replaced by a spot-transit model whose geometry is shared between all channels and sampled with the atmosphere. Occulted and unocculted regions can then be described by the same spot temperature, so that the spot crossings constrain the contamination of the spectrum \citep[as proposed by][]{Murray2026}. The degeneracies between the size, contrast, and position of a spot would be marginalised over, and their uncertainty would reach the atmospheric posterior. In a fit of several visits, one atmosphere can be shared while the active regions differ between visits, as they do for TRAPPIST-1\,b \citep{Lim2023}. Other stellar signals, such as flares and slow changes of the stellar flux, can enter the same model as functions of time instead of being removed during the reduction. The same framework can sample the limb darkening and the orbit (Fig.~\ref{fig:schematic}). By extension it can also sample other signals that exist only in the shape of the lightcurves, such as the difference between the morning and evening limbs \citep{Espinoza2024}, and eclipses and phase curves \citep{Kempton2023}. We will develop these extensions of \licar{} in future work.

\onecolumn
\section{Additional figures}
\label{app:figures}

\begin{figure*}[!ht]
  \centering
  \includegraphics[width=0.75\textwidth]{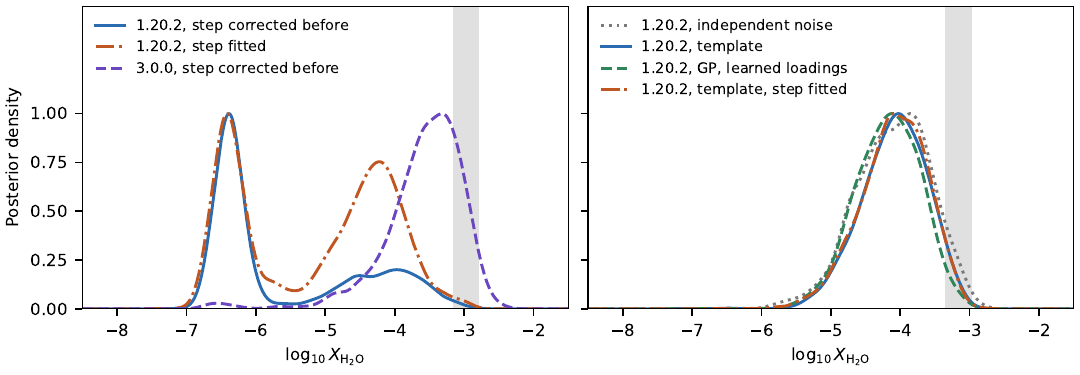}
  \caption{Posterior of the water abundance from the G395H data alone. Left: the traditional two-step analysis, with the tilt step corrected before the fit or fitted, and with the two pipeline versions. Right: \licar{} with different noise treatments and with the tilt step fitted. Each curve is scaled to a peak of 1. The grey band is the 68\% interval of the same analysis of all three data sets.}
  \label{fig:h2o}
\end{figure*}

\begin{figure*}[!ht]
  \centering
  \includegraphics[width=0.85\textwidth]{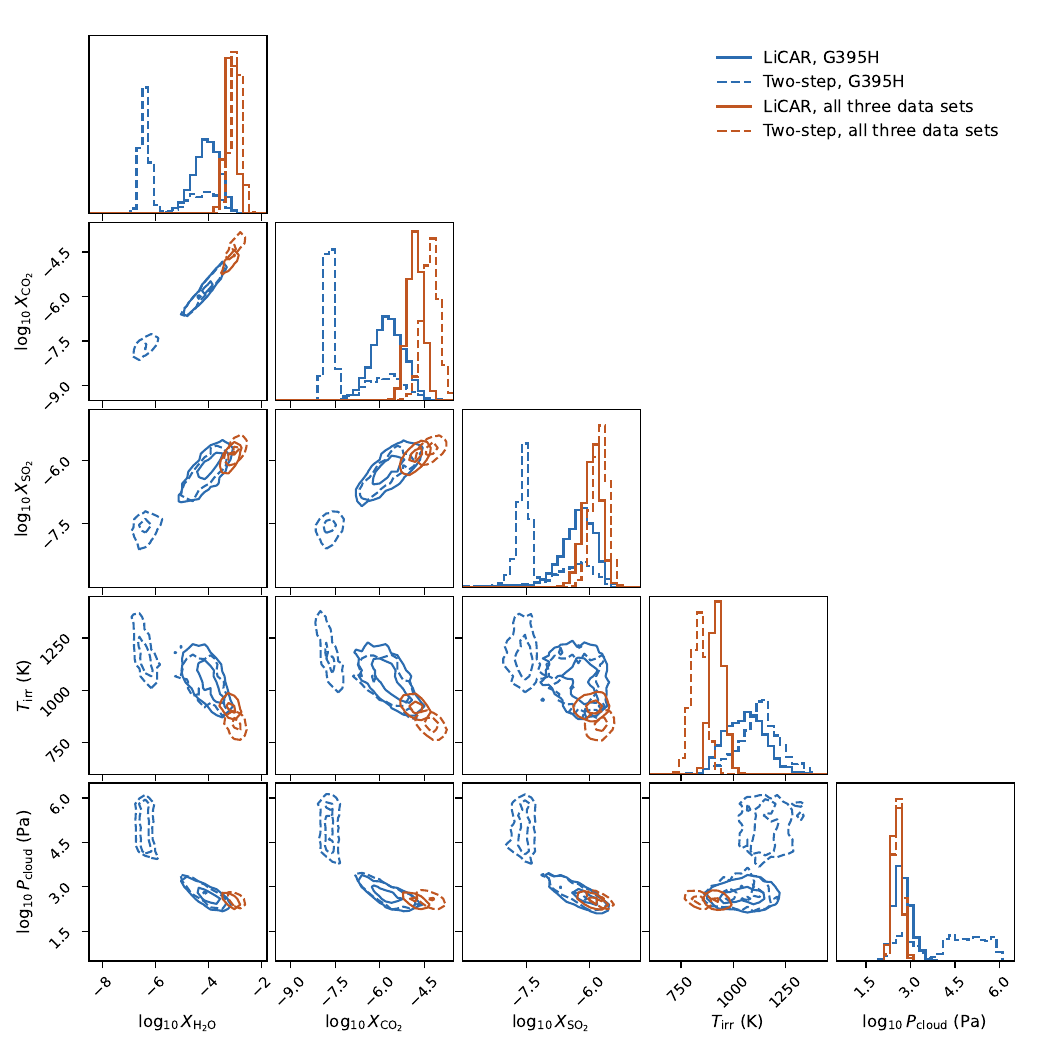}
  \caption{Posteriors of the atmospheric parameters from \licar{} with the template (solid) and the traditional two-step analysis (dashed), for G395H alone (blue) and all three data sets (orange). The contours enclose 39\% and 86\% of each posterior.}
  \label{fig:corner}
\end{figure*}

\begin{figure*}[!ht]
  \centering
  \includegraphics[width=0.7\textwidth]{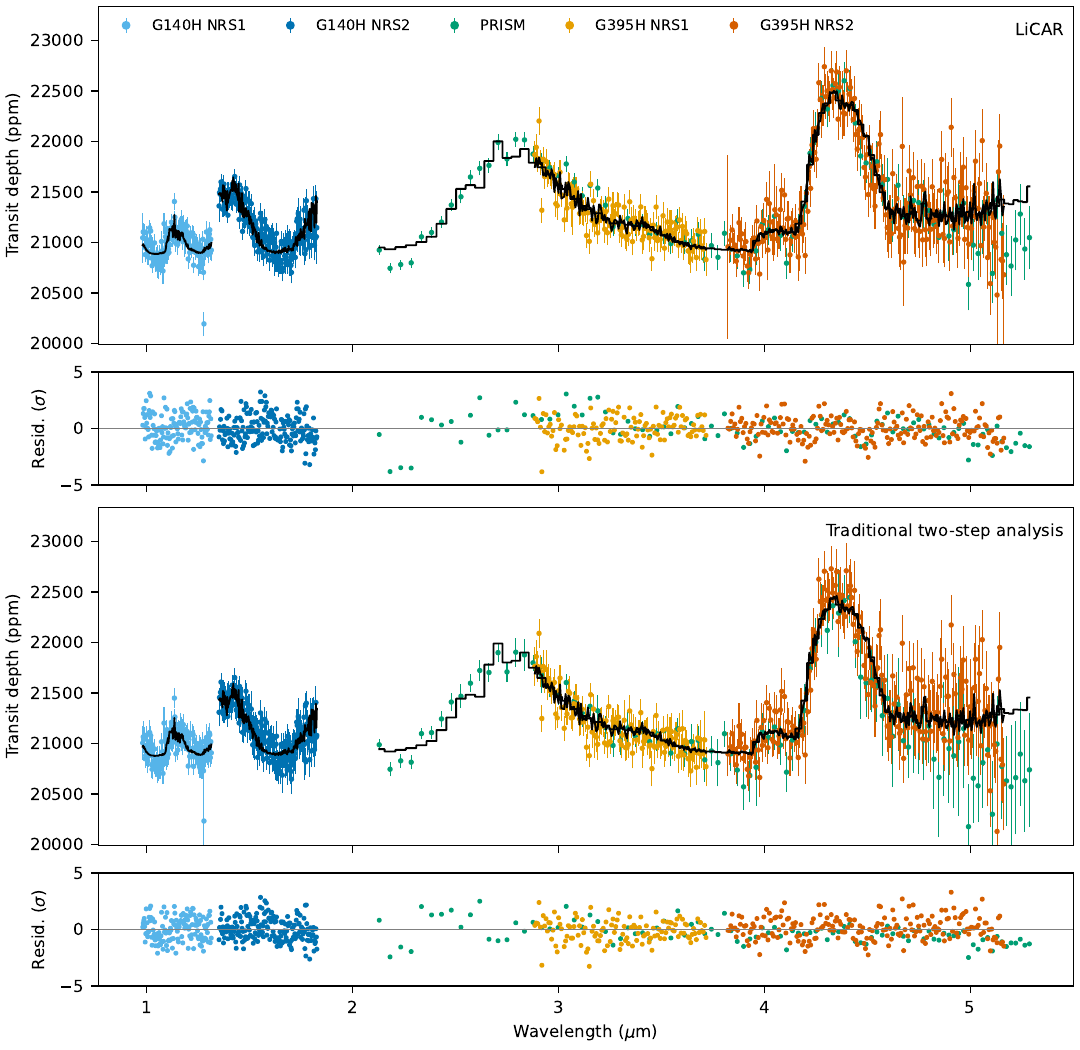}
  \caption{Transmission spectrum of WASP-39\,b from all three data sets. Top: the \licar{} spectrum, obtained by fitting the depth of each channel with the other parameters at their best-fitting values (Sect.~\ref{sec:method}), with the \licar{} model at the maximum-likelihood point. This spectrum is shown for display only and is not fitted. Bottom: the spectrum extracted in the first step of the traditional two-step analysis, with the best fit of the second step. Each data set is shifted by its fitted depth offset, relative to G395H NRS2 for \licar{} and to G395H for the two-step analysis. The residuals are in units of the depth uncertainties.}
  \label{fig:spectrum}
\end{figure*}

\end{appendix}

\end{document}